\documentclass[10.5pt,reqno]{article}
\usepackage{booktabs}
\usepackage{amssymb,amsmath,amsthm,mathtools,wasysym,calc,verbatim,enumitem,tikz,pgfplots,url,mathrsfs,fullpage,bbm,comment}
\usepackage[noadjust]{cite}
\usepackage{authblk}
\usepackage{comment,fullpage}
\usepackage[normalem]{ulem}
\ifdefined\IfPackageAtLeastT
\IfPackageAtLeastT{amsmath}{2025-05-18}{\mathtoolsset{showonlyrefs}}
\fi
\pgfplotsset{compat=1.18}
\setlist[enumerate]{itemsep=2pt,topsep=4pt}
\setlist[itemize]{itemsep=2pt,topsep=4pt}
\allowdisplaybreaks[1]
\usepackage{mathabx}
\usepackage{cancel,tikz-cd,array,esvect}
\usepackage{thmtools,thm-restate}

\makeatletter
\@ifundefined{newcounteralias}{}{%
  \renewcommand*{\thmt@autorefsetup}{%
    \@xa\def\csname\thmt@envname autorefname\@xa\endcsname\@xa{\thmt@thmname}}%
}
\makeatother

\usepackage[hidelinks]{hyperref}
\usepackage[capitalize,nameinlink,noabbrev]{cleveref}
\hypersetup{pdftitle={Multiplicative Locally Testable Codes from Coset Complexes with Matrix Entries}}

\newtheorem{theorem}{Theorem}[section]
\newtheorem{proposition}[theorem]{Proposition}
\newtheorem{lemma}[theorem]{Lemma}

\newtheorem{fact}[theorem]{Fact}

\newtheorem*{claim*}{Claim}

\theoremstyle{definition}
\newtheorem{definition}[theorem]{Definition}
\newtheorem{example}[theorem]{Example}
\newtheorem{question}[theorem]{Question}

\theoremstyle{remark}
\newtheorem*{remark*}{Remark}
\newtheorem{remark}[theorem]{Remark}

\crefalias{prop}{proposition}
\crefalias{obs}{observation}
\crefname{thm}{Theorem}{Theorems}
\Crefname{thm}{Theorem}{Theorems}
\crefname{conj}{Conjecture}{Conjectures}
\Crefname{conj}{Conjecture}{Conjectures}
\crefname{claim}{Claim}{Claims}
\Crefname{claim}{Claim}{Claims}
\crefname{fact}{Fact}{Facts}
\Crefname{fact}{Fact}{Facts}
\crefname{observation}{Observation}{Observations}
\Crefname{observation}{Observation}{Observations}
\crefname{question}{Question}{Questions}
\Crefname{question}{Question}{Questions}
\crefname{problem}{Problem}{Problems}
\Crefname{problem}{Problem}{Problems}
\crefname{process}{Process}{Processes}
\Crefname{process}{Process}{Processes}

\makeatletter
\ifdefined\AddToHookWithArguments
\AddToHookWithArguments{cmd/@cref/before}{%
  \begingroup
    \in@{page}{#1}%
    \ifin@\else\noeqref{#2}\fi
  \endgroup}
\AddToHookWithArguments{cmd/@@setcrefrange/before}{\noeqref{#2,#3}}
\fi

\AddToHook{cmd/cref@label/before}{%
  \ifx\df@label\@empty\else
    \ifx\cref@currentlabel\@empty
      \protected@edef\cref@currentlabel{[equation][\arabic{equation}][]\@currentlabel}%
    \fi
  \fi}
\makeatother

\renewcommand{\phi}{\varphi}
\makeatletter
\NewCommandCopy{\preamble@inlineopen}{\(}
\NewCommandCopy{\preamble@inlineclose}{\)}
\RenewDocumentCommand{\(}{}{%
  \ifmmode
    \begingroup
    \def\){\bigr)\vphantom{)}\endgroup}%
    \bigl(%
  \else
    \preamble@inlineopen
    \let\)\preamble@inlineclose
  \fi}
\makeatother
\renewcommand{\leq}{\le}
\renewcommand{\geq}{\ge}
\newcommand{\one}{\mathbf{1}}

\providecommand{\cF}{\mathcal F}

\newcommand{\cV}{\mathcal V}

\newcommand{\cS}{\mathcal S}
\newcommand{\cP}{\mathcal P}

\newcommand{\E}{\mathbb{E}}
\newcommand{\F}{\mathbb{F}}

\def\1{\mathbbm{1}}

\usetikzlibrary{positioning,arrows.meta,calc}

\renewcommand{\le}{\leqslant}
\renewcommand{\ge}{\geqslant}

\newcommand{\dist}{\operatorname{dist}}
\newcommand{\wt}{\operatorname{wt}}

\newcommand{\Span}{\operatorname{span}}
\newcommand{\codim}{\operatorname{codim}}
\newcommand{\stars}{T}

\newcommand{\RS}{\operatorname{RS}}
\newcommand{\Lift}{\operatorname{Lift}}

\newcommand{\SL}{\mathrm{SL}}

\newcommand{\x}{\times}



\title{Good Multiplicative Locally Testable Codes from Coset Complexes over Matrix Algebras}
\author{Anqi Li}
\affil{University of Washington, \, aqli@cs.washington.edu}
\date{}

\begin{document}

\maketitle
\begin{abstract}
We construct locally testable codes (LTCs) with constant
rate, relative distance, soundness, and locality within the framework of codes on simplicial high-dimensional expanders (HDXs) of Dinur, Liu, and Zhang~\cite{DLZ25}. Moreover, our construction naturally gives triples of LTCs $(C_1,C_2,C_3)$ that admit a common
transitive group action and satisfy the \emph{multiplication property}: the
coordinatewise product of any codeword of $C_1$ and any codeword of $C_2$ lies in $C_3$. Our codes are obtained by equipping a  variant of the
Kaufman-Oppenheim \cite{KO18} coset complex over a matrix algebra with lifted Reed-Solomon codes~\cite{GKS13}. In our
construction, the local code at each vertex of the complex is a tensor code, and the codes
$C_1$, $C_2$, and $C_3$ can all be taken to be high-degree polynomial codes.
\end{abstract}

\section{Introduction}\label{sec:intro}

A locally testable code (LTC) is an error-correcting code equipped with
a randomized tester which queries only a few coordinates of a given
word. The tester always accepts codewords and rejects with good
probability if the word is far from every codeword.

\begin{definition}[Locally testable code]\label{def:ltc}
Let $\epsilon>0$ and let $\rho:\mathbb R_{\ge0}\to\mathbb R_{\ge0}$
be a strictly increasing function with $\rho(0)=0$. A code
$C\subseteq\Sigma^N$ over a finite alphabet $\Sigma$ is
\emph{$(Q,\epsilon,\rho(\cdot))$-locally testable} if there is a
randomized tester which queries at most $Q$ coordinates of a given
word $f\in\Sigma^N$, always accepts codewords, and satisfies
\[
 p:=\Pr[\text{the tester rejects }f]\le\epsilon
 \quad\Longrightarrow\quad \dist(f,C)\leq \rho(p),
\]
where $\dist(f,C)$ denotes the relative Hamming distance of $f$ from $C$. When $\epsilon=1$ and $\rho(p)=p/\kappa$ for some $\kappa>0$,
we say that the tester has \emph{soundness} at least $\kappa$.
\end{definition}

Locally testable codes originated in the early works on program
checking~\cite{BLR93} and probabilistically checkable proofs
(PCPs)~\cite{BFLS91,AS98,ALMSS98}, in the form of low-degree tests
for polynomials~\cite{RS96}. Goldreich and Sudan~\cite{GS06} initiated
the systematic study of LTCs, following which there was a long line of
works~\cite{GS06,BS08,Din07,KMRS17} that constructed codes with increasingly nearly
optimal parameters. Whether there are LTCs with the \emph{c$^3$ property}, namely
constant rate, constant relative distance, and a constant number of queries,
was a major open problem in the field until it was resolved in the landmark works of Dinur, Evra, Livne, Lubotzky, and Mozes \cite{DinurELLM22} and
Panteleev and Kalachev \cite{PanteleevK22}.

\paragraph{LTCs with multiplication.}
Of particular interest to us are LTCs which also support multiplication.
The classical example is given by Reed-Muller codes. Let
$\mathrm{RM}_{\F}(m,d)$ denote the code of evaluations of polynomials
of total degree at most $d$ on $\F^m$, where $\F$ is a finite field.
Then
\[
 \mathrm{RM}_{\F}(m,d)\odot\mathrm{RM}_{\F}(m,d')
 \subseteq \mathrm{RM}_{\F}(m,d+d'),
\]
where $\odot$ denotes coordinatewise multiplication. More generally,
we say that a triple of linear codes $C_1,C_2,C_3\subseteq\F^N$ has
the \emph{multiplication property} if $C_1\odot C_2\subseteq C_3$.

For instance, given codewords $f\in C_1$, $g\in C_2$ and $h\in C_3$,
one can check whether $f\odot g=h$ simply by checking whether
$f(i)g(i)=h(i)$ at a uniformly random coordinate $i$. Indeed, if
$f\odot g\ne h$, then these are two distinct codewords of $C_3$, so
the check fails with probability at least the relative distance of
$C_3$. Multiplication plays a central role in arithmetization and
algebraic PCPs~\cite{BFL91,AS98,ALMSS98}, code-based interactive
proofs~\cite{Mei13} and secure multiparty computation~\cite{BGW88,CDM00}.

Reed-Muller codes are also locally testable~\cite{RS96,AKKLR05}.
It is thus natural to ask how much better one can do than Reed-Muller
codes while retaining the multiplication property. To put this question
in perspective, observe that any assignment of values to at most $d+1$
distinct points extends
to a codeword of $\mathrm{RM}_{\F}(m,d)$.\footnote{For each of the
points $u$, take the product, over all other points $v$, of an affine
linear function which is one at $u$ and zero at $v$. These polynomials
interpolate arbitrary values on the given points.}
Thus, after $d+1$ queries, the answers are always consistent with some
codeword. 
Since $\dim\mathrm{RM}_{\F}(m,d)\le\binom{m+d}{d}
 \le (1+\log_2 N)^d$, it follows that to be testable with a constant
number of queries the dimension of the code is at most \emph{polylogarithmic} in
the block length $N=|\F|^m$.

A natural approach is to revisit the constructions of c$^3$-LTCs
of~\cite{DinurELLM22,PanteleevK22}, which build on the expander codes of
Tanner~\cite{Tan81} and Sipser and Spielman~\cite{SS96}. For instance,
in~\cite{DinurELLM22} one assigns a bit to each square of a cubical complex
and requires that the bits on the squares containing any given edge
form a codeword of a small \emph{local} code. Notice that if we could
choose the local codes on each edge to satisfy the multiplication
property, the global codes would automatically inherit this property.
The difficulty is to do so while retaining the $c^3$ property.

\begin{table}[!htp]
\centering
\small
\begin{tabular}{@{}lllll@{}}
\toprule
 & rate & distance & queries & multiplication\\
\midrule
$\mathrm{RM}_\F(m,d)$, $k$ queries & $\le(\log_2N+1)^k/N$ & $1-d/|\F|$ & $k\ge d+2$ & degrees add\\
\cite{DinurELLM22,PanteleevK22} & $\Omega(1)$ & $\Omega(1)$ & $O(1)$ & none\\
\text{This work} & $\Omega(\mathrm{poly}(q))$ & $\Omega(\mathrm{poly}(s^{-1})$ & $s$ & $C_1\odot C_2\subseteq C_3$\\
\bottomrule
\end{tabular}
\caption{Comparison of the code parameters in this work with Reed-Muller and the cubical $c^3$-LTCs. Here $q=s^{64}$ and $s$ is a sufficiently large power of two.}\label{tab:rm}
\end{table}

Towards this goal, Dinur, Liu and Zhang~\cite{DLZ25} constructed
multiplicative codes by placing Reed-Solomon codes on the edges of
the simplicial complexes of Kaufman and Oppenheim~\cite{KO18}. However,
as we explain in \cref{sec:dlz}, the degrees for which they prove local
testability are too small for their constant rate bound to apply.

Another property that we would like is that of \emph{transitivity}.
For instance, translations of $\F^m$ act transitively on the evaluation
points and also an automorphism of Reed-Muller codes on $\F^m$. Similarly, in
\cite{DLZ25}, the group that acts transitively on the triangles is that of left
multiplication which is an automorphism the codes for every choice of degree.
This leads us to the following question.

\begin{question}\label{q:main}
Are there families of triples of linear codes $C_1,C_2,C_3\subseteq\F^N$
over a fixed finite field such that
\begin{enumerate}
\item all three codes are c$^3$-LTCs,
\item $C_1\odot C_2\subseteq C_3$, and
\item there is a transitive group action on the coordinates preserving
      each of the three codes?\footnote{Without transitivity, we have the trivial construction given by
      $C_1=A\oplus R$, $C_2=R\oplus A$ and $C_3=A\oplus A$, where $A$
      is any linear c$^3$-LTC and $R$ is the repetition code of the same
      length. These codes satisfy (1) and (2). (3) fails because  every
      permutation preserving $C_1$ must preserve the second half, ruling out transitivity.}
\end{enumerate}
\end{question}

In this work, we answer this question in the affirmative. Throughout, let $s$ be a sufficiently large power of two and define
\begin{equation}\label{eq:parameters}
 q=s^{64},\qquad \delta=s^{-2},\qquad \lambda=\frac{1}{\sqrt q-1}=\frac1{s^{32}-1} \quad\text{and}\quad \Delta_0=\delta(\delta-\lambda)(\delta-2\lambda)=\Omega(s^{-6}).
\end{equation}

\begin{theorem}\label{thm:main}
For every sufficiently large power of two $s$, there is an explicit family
of triples of $\F_s$-linear codes\footnote{\label{fn:binary}We have the same result $\F_2$ by considering
$C_j\cap\F_2^N$.} $C_1,C_2,C_3\subseteq\F_s^N$, with block
lengths $N\to\infty$, with the following properties.
\begin{enumerate}
\item \textup{\textbf{Multiplication.}} The coordinatewise product of a codeword
      of $C_1$ and a codeword of $C_2$ is a codeword of $C_3$; that is,
      $C_1\odot C_2\subseteq C_3$.
\item \textup{\textbf{Transitivity.}} There is a group acting transitively
      on the $N$ coordinates and preserving each of $C_1,C_2,C_3$.
\item \textup{\textbf{Rate.}} $\dim C_j\ge 3N/(4q^{15})$ for $j=1,2,3$.
\item \textup{\textbf{Distance.}} Each $C_j$ has relative distance at least $\Delta_0$.
\item \textup{\textbf{Local testability.}} Each $C_j$ is an
      $(s,1,\rho(\cdot))$-locally testable code with $\rho(p)=s^{31}p$, whose tester
      accepts every codeword with probability one (\cref{def:ltc}).
\end{enumerate}
\end{theorem}

\subsection{Proof overview}\label{sec:overview}

Our codes build on the HDX code framework of Dinur, Liu, and Zhang \cite{DLZ25}.
In our context, the code is built out of two objects: first, a
two-dimensional simplicial complex $X$ that is a high-dimensional expander, and
second, a collection of local codes $C_e\subseteq\F^{T(e)}$, one for each edge $e\in X(1)$,
where $T(e)$ is the set of triangles containing $e$. The corresponding HDX code is
\[
 C=\bigl\{w\in\F^{X(2)}:\ w|_{T(e)}\in C_e\ \ \forall e\in X(1)\bigr\}.
\]
In words, a codeword assigns a bit to every triangle of the complex, and every
edge carries the parity checks of its local code, which involve only the
triangles containing that edge. The main properties of an HDX code are as follows.
\begin{enumerate}
\item \emph{Distance.} The expansion of $X$ lifts the distance of the local codes
      $C_e$ to a lower bound on the distance of $C$.
\item \emph{Rate.} Before \cite{DLZ25}, the dimension of an HDX code was bounded
      mainly by counting constraints, that is, by showing that the local codes
      impose fewer linear constraints than there are bits in the code, one per
      triangle.\footnote{Strictly speaking, our codes are over $\F_s$ for a large
      power of two $s$, so each triangle carries $\log_2s$ bits; the binary codes of
      \cref{fn:binary} have one bit per triangle.} Since every triangle lies in
      three edges, this requires local codes of rate above $2/3$, which for the
      codes of \cite{DLZ25} rules out both local testability and multiplication
      (\cref{sec:dlz}). Dinur, Liu, and Zhang instead introduced \emph{planting
      codewords}: they choose the local codes so that a large family of
      codewords can be written down explicitly, which bounds the dimension of $C$
      from below.
\item \emph{Local testability.} The natural test for $C$ chooses a random edge $e$
      and checks whether $w|_{T(e)}\in C_e$. To analyze this test, one studies the
      code around a single vertex. For a vertex $v$, let $T(v)$ be the set of
      triangles containing $v$, and let
      \[
       C_v=\bigl\{f\in\F^{T(v)}:\ f|_{T(e)}\in C_e\ \ \forall e\ni v\bigr\}
      \]
      be the \emph{local code} at $v$. We say that $C_v$ is \emph{locally testable} if the
      same test, restricted to the edges at $v$, is a good test for $C_v$: a word on
      $T(v)$ that passes it for most edges $e\ni v$ is close to $C_v$.\footnote{Formally,
      we use the closely related notion of agreement testability
      \cite{DinurELLM22,DLZ25}, defined in \cref{sec:testing}.} A local-to-global
      argument \cite[Section~5]{DLZ25} then shows that $C$ is locally testable,
      provided that the links of $X$ expand well compared with the quality of
      the local tests and the distance of the $C_e$ (\cref{prop:soundness}).
\end{enumerate}
The main reason why Dinur, Liu, and Zhang were unable to obtain LTCs from their
HDX codes is the tension between needing the local codes $C_v$ to be locally
testable and being able to bound the rate of $C$. Next, we briefly recap their
construction and explain in detail where this obstruction arises. Then we
discuss how it motivates our construction, which resolves the tension. 

\subsubsection{HDX codes of Dinur, Liu and Zhang \cite{DLZ25}}\label{sec:dlz}

\paragraph{The complex.}\label{subsec:complex-DLZ} The complexes of \cite{DLZ25} are a small modification of
the coset complexes of Kaufman and Oppenheim \cite{KO18}. Let $R_n=\F_q[t]/(\varphi)\cong\F_{q^n}$,
where $\varphi$ is a primitive polynomial of degree $n$ and define
\begin{multline*}
     K_1= \left\{
\begin{pmatrix}
1 & 0 & 0 \\
ct^2 & 1 & at \\
bt & 0 & 1
\end{pmatrix}
: a,b,c \in \mathbb{F}_q
\right\},\,
 K_2=\left\{
\begin{pmatrix}
1 & bt & 0 \\
0 & 1 & 0 \\
at & ct^2 & 1
\end{pmatrix}
: a,b,c \in \mathbb{F}_q
\right\} \\ \quad\text{and}\quad
\left\{
\begin{pmatrix}
1 & at & ct^2 \\
0 & 1 & bt \\
0 & 0 & 1
\end{pmatrix}
: a,b,c \in \mathbb{F}_q
\right\}.
\end{multline*}

\begin{figure}[!htp]
\centering
\begin{tikzpicture}[scale=1.05]
 \coordinate (u) at (0,0); \coordinate (v) at (3,0);
 \foreach \k/\x/\y in {1/-0.3/1.7,2/0.9/2.1,3/2.1/2.1,4/3.3/1.7} {
   \coordinate (w\k) at (\x,\y);
   \fill[green!50!black,opacity=0.10] (u)--(v)--(w\k)--cycle;
   \draw[green!50!black,thin] (u)--(w\k)--(v);
   \fill[green!50!black] (w\k) circle (2.3pt);
 }
 \draw[very thick] (u)--(v);
 \fill[blue!70!black] (u) circle (2.8pt); \fill[red!70!black] (v) circle (2.8pt);
 \node[left=3pt] at (u) {$gK_1$};
 \node[right=3pt] at (v) {$gK_2$};
 \node[above] at (1.5,2.25) {\small  vertices $g\,e_{23}(\alpha t)K_3$, $\alpha\in\F_q$};
 \node at (1.5,-0.55) {\small edge $e$, \ $T(e)=\{g\,e_{23}(\alpha t):\alpha\in\F_q\}$};
\end{tikzpicture}
\caption{An edge of the complex in \cite{DLZ25}, together with its incident triangles $T(e)$. 
}\label{fig:dlz-complex}
\end{figure}
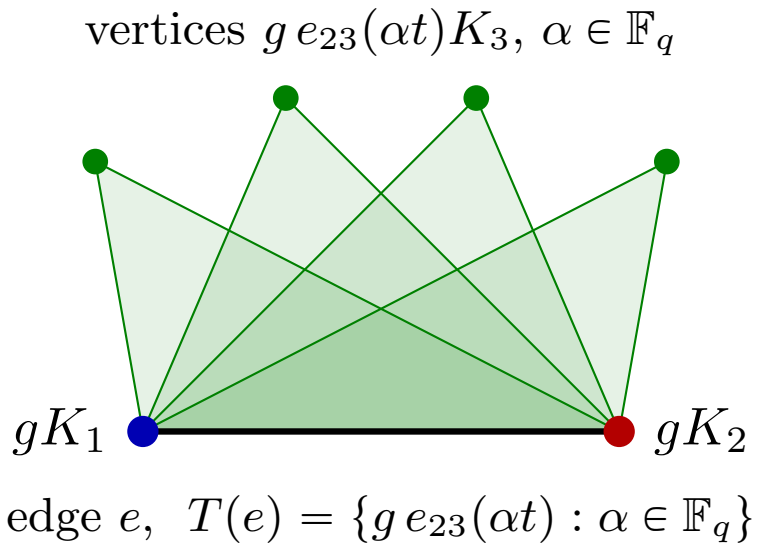

Each $K_i$ has $q^3$ elements, and
let $G=\langle K_1,K_2,K_3\rangle \simeq \mathrm{SL}_3(R_n)$. The vertices of
the complex in \cite{DLZ25} correspond to the cosets $gK_i$ for $i = 1,2,3$. The triangles are the
triples $\{gK_1,gK_2,gK_3\}$ for $g\in G$, and can therefore be identified with the corresponding $g \in G$. Two vertices $gK_i,gK_j$ form an edge if the cosets intersect, and the
triangles containing this edge correspond to the elements of a coset $gH_k$ and $H_k=K_i\cap K_j=\{e_{k,k+1}(\alpha t):\ \alpha\in\F_q\}$ for $\{i,j,k\}=\{1,2,3\}$ (see \cref{fig:dlz-complex}).

\paragraph{The codes.} On every edge, the triangles are parametrized by $\alpha\in\F_q$, and
\cite{DLZ25} define the local code $C_e$ to be the Reed-Solomon code of degree $d$ in $\alpha$. The resulting HDX
code $C_{n,d}$ is parameterized by the degree $n$ of the field extension and the degree $d$ of the local codes. Dinur, Liu, and Zhang show the following
(see \cite[Theorem~1.3]{DLZ25}):
\begin{enumerate}
\item \emph{Rate.} $\dim C_{n,d}\ge\dim\mathrm{RM}_{\F_q}(n/3,d)$, and $C_{n,d}$ has linear dimension if
      $d>2q/3$.
\item \emph{Distance.} $C_{n,d}$ has constant relative distance if $d<q-\Omega(\sqrt q)$.
\item \emph{Local testability.} If $q$ is prime and $d<q/4$, then $C_{n,d}$ is locally
      testable with $d+2$ queries.
\item \emph{Multiplication.} If $w_1\in C_{n,d_1}$ and $w_2\in C_{n,d_2}$, then $w_1\odot w_2\in C_{n,d_1+d_2}$.
\end{enumerate}

\paragraph{Tension in the degree $d$.} These requirements place contrasting restrictions on $d$.
\begin{enumerate}
\item \emph{A good bound on the rate needs $d$ to be large.} Every triangle lies in
      three edges and every edge in $q$ triangles, so there are $3N/q$ edges, where
      $N=|G|$ is the size of the complex. The Reed-Solomon on each edge imposes $q-1-d$ linear constraints, and dimension counting therefore gives
      $\dim C_{n,d}\ge N\bigl(1-3 \cdot \tfrac{q-1-d}{q}\bigr)$, which is positive if and only if
      $\tfrac{d+1}q>\tfrac23$. 
      
      To get a rate bound when the degree $d$ is below this threshold, \cite{DLZ25} ``plant codewords''. In brief, they embed the triangles into $\F_q^{9n}$ so that the triangles of every edge form an affine line. Now, a polynomial of
      total degree at most $d$ has degree at most $d$ on every line, so it
      restricts to a codeword (see \cref{fig:planting}).

      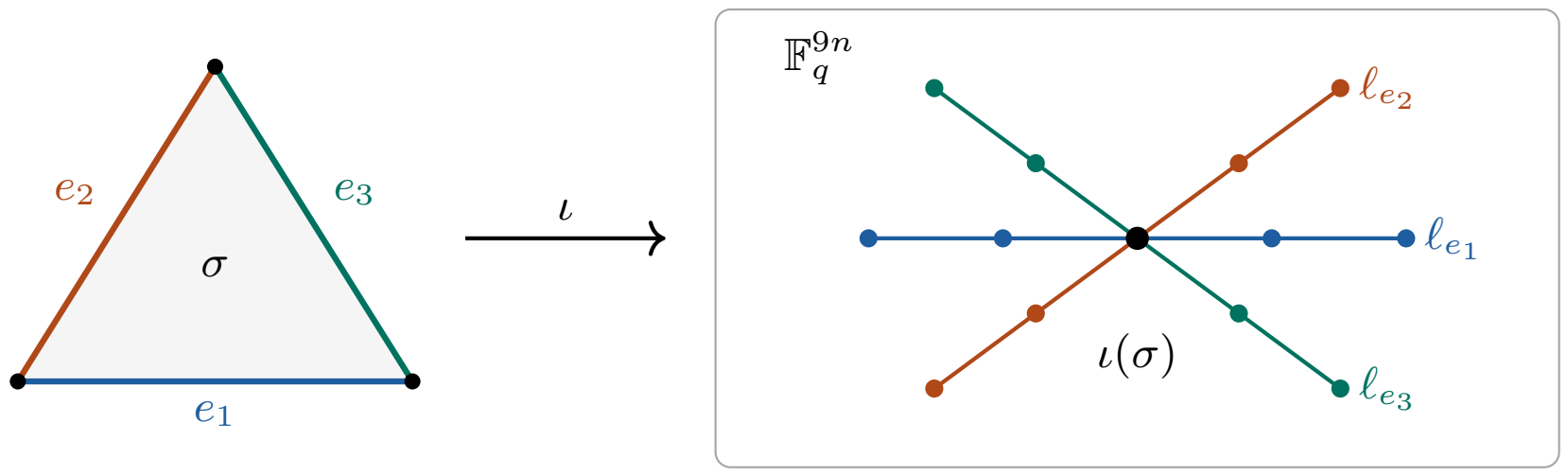
\begin{figure}[!htp]
\centering
\begin{tikzpicture}[every node/.style={font=\small}]
  \definecolor{first}{RGB}{30,93,160}
  \definecolor{second}{RGB}{176,72,24}
  \definecolor{third}{RGB}{0,114,96}

  \coordinate (a) at (0,1.20);
  \coordinate (b) at (-1.38,-1);
  \coordinate (c) at (1.38,-1);
  \fill[black!4] (a)--(b)--(c)--cycle;
  \draw[first,very thick]  (b)--node[below] {$e_1$} (c);
  \draw[second,very thick] (b)--node[above left] {$e_2$} (a);
  \draw[third,very thick]  (a)--node[above right] {$e_3$} (c);
  \foreach \v in {a,b,c} \fill (\v) circle (1.6pt);
  \node at (0,-.20) {$\sigma$};

  \draw[->,thick] (1.75,0)--node[above] {$\iota$} (3.15,0);

  \begin{scope}[shift={(6.45,0)}]
    \draw[black!35,rounded corners=3pt]
      (-2.95,-1.60) rectangle (2.95,1.60);
    \node at (-2.22,1.26) {$\F_q^{9n}$};
    \foreach \dx/\dy/\col/\idx in
      {1.88/0/first/1,1.42/1.05/second/2,1.42/-1.05/third/3}{
      \draw[\col,thick] ({-\dx},{-(\dy)})--(\dx,\dy)
        node[right] {$\ell_{e_{\idx}}$};
      \foreach \t in {-1,-.5,.5,1}
        \fill[\col] ({\t*\dx},{\t*\dy}) circle (1.8pt);
    }
    \fill (0,0) circle (2.3pt);
    \node at (0,-.82) {$\iota(\sigma)$};
  \end{scope}
\end{tikzpicture}
\caption{$\ell_e=\iota(T(e))=\{u_e+\alpha v_e:\alpha\in\F_q\},\qquad
\deg P\le d\ \Longrightarrow\ \deg_\alpha P(u_e+\alpha v_e)\le d.$}
\label{fig:planting}
\end{figure}

      However, $N=|\SL_3(\F_{q^n})|\ge q^{8n}/2 \Leftrightarrow n=O(\log_qN)$, and for
      fixed $q$ and $d$ this bound is $\binom{n/3+d}{d}=O(\log N)^d$ which is a vanishing
      fraction of $N$. That is, if we wanted to get a code with constant rate, then the only known way to do so is still from dimension counting in the regime of $d>2q/3$.
\item \emph{The multiplication property needs $d$ to be small.} Since
      $C_{n,d}\odot C_{n,d}\subseteq C_{n,2d}$, and every function on $\F_q$ has degree at most $q-1$,
      the multiplication property is nontrivial only if $2d<q-1$, that is,
      $d<\tfrac{q-1}2$. This is incompatible with the threshold $d>\tfrac{2q}3$ needed for
      constant rate.
\item \emph{Local testability of the local codes $C_v$ needs $d$ to be small.}
 Even if we relax the multiplication property and instead just seek for $c^3$-LTCs, we still fun into an obstruction. To prove local testability of the
entire code, Dinur, Liu, and Zhang \cite{DLZ25} first shows a suitable notion of local
testability of the local codes $C_v$ and then lift this to get local testability of the global code. We now show that,
with their choice of Reed-Solomon local codes, this approach
breaks down as soon as $d\ge\lfloor(q-1)/2\rfloor$, and
      in particular in the aforementioned regime $d>\tfrac{2q}3$ for constant rate.

To that end, we look at the vertex
$K_3$ with incident triangles indexed by $(a,b,c)\in\F_q^3$. The edges through $K_3$ are given by the lines $\{(x,b,c):x\in\F_q\}$ and $\{(a,y,ay+c):y\in\F_q\}$, and the local code at $v$ corresponds to
\[
 C_{K_3}\cong C_{d,d}=\bigl\{f:\F_q^3\to\F_q:\ \deg_xf(x,b,c)\le d\ \text{and}\ \deg_yf(a,y,ay+c)\le d\ \text{for all }a,b,c\bigr\}.
\]
The local testability of $C_{K_3}$ 
is essentially about the following question: Suppose that for each edge $e$ through $K_3$ we are given a local
view $z_e\in C_e$, i.e., a polynomial of degree at most $d$ on the
corresponding line. Suppose further that on a random triangle the
two local views agree with probability $1-\eta$. Must there be a
single codeword $f\in C_{d,d}$ such that $f|_{T(e)}=z_e$ for most
edges $e$ through $K_3$?

For $d\geq \tfrac{q-1}{2}$, the answer to the question is in fact no even for
$\eta=1/q$. Indeed, we may write 
\[
 \one[x=y]=1-(x-y)^{q-1}=P(x,y)-S(x,y)
\]
for some polynomials with $\deg_x P\le d$ and $\deg_y S\le d$. We let the local views on the lines of the first family be the local views on the lines of the first family
be $P(x,b)$ and those on the lines of the second family be
$S(a,y)$. Then the two local views disagree precisely on the triangles
$(a,b,c)$ with $a=b$, which happens with probability $1/q$.

However, each edge through $K_3$ contains exactly one such triangle,
and on each such triangle any $f\in C_{d,d}$ must disagree with at
least one of the two local views, meaning 
\[
 \Pr_{e\ni K_3}\bigl[f|_{T(e)}\neq z_e\bigr]\ge\tfrac12.
\]

Since $q^{-1}$ is much smaller than the second largest eigenvalue of the link  is about $q^{-1/2}$ and the
local-to-global theorem of \cite[Theorem~5.5]{DLZ25} needs the eigenvalue of the link 
to be smaller than the parameter for testability on the local views, \cite{DLZ25} is unable to
lift local testability from the local codes to the global code.\footnote{Of course, this does not
rule out that the global code is locally testable. It is an interesting question of finding other ways to prove local testability.}
\end{enumerate}

\subsubsection{Our construction}\label{sec:overview-ours}

Our construction uses a different modification of the coset complex of Kaufman
and Oppenheim,\footnote{We were in large part inspired to look for this
modification by a suggestion of \cite[Section~1.2]{DLZ25}.} and different local codes $C_e$. We now
discuss each of these two modifications, and how together they resolve the
tension above.

\paragraph{A coset complex with matrix entries.} As in \cite{DLZ25}, the overall geometric structure of our complex is essentially the coset complex structure of \cite{KO18}. Recall that one of the main features of the construction is that the triangles can be identified with elements of the group generated by the elementary matrices $e_{i,i+1}(u)$. Instead of letting $u$ take values in $\{\alpha t:\alpha\in\F_q\}$, in our \emph{matrix coset complex} we will instead let $u$ take values in a (subspace of) non-commutative algebra, or equivalently be thought of as $4 \times 4$ matrices over $\F_q[t]/(t^m)$ for some suitable $m$ (see \cref{lem:matrix-model}). That is, it will turn out that for $V=\Span\{x,y,z\}$, where $x,y,z$ are the generators of the non-commutative algebra $A_m$ of \cref{def:algebra}, and
$W=\Span\{zx,xz,zy,yz\}$, we have 
\begin{multline*}
 K_1=\left\{\begin{pmatrix}1&0&0\\C&1&A\\B&0&1\end{pmatrix}:\ A,B\in V,\ C\in W\right\},\qquad
 K_2=\left\{\begin{pmatrix}1&B&0\\0&1&0\\A&C&1\end{pmatrix}:\ A,B\in V,\ C\in W\right\},\\
 \text{and}\quad
 K_3=\left\{\begin{pmatrix}1&A&C\\0&1&B\\0&0&1\end{pmatrix}:\ A,B\in V,\ C\in W\right\}.
\end{multline*}
In particular, we may then describe the complex with $G=\langle K_1,K_2,K_3\rangle$ and the vertices, edges, and triangles satisfy the same relations as we've seen in \cref{subsec:complex-DLZ}. The triangles
containing an edge now form a coset of $U_k=\{e_{k,k+1}(u):u\in V\}$. The main feature of the triangles incident to an edge is that they are parametrized by the three coordinates $(\alpha,\beta,\gamma)\in\F_q^3$ of $u=\alpha x+\beta y+\gamma z$, instead of simply by a single parameter $\alpha$. We will soon see how this flexibility with more parameters is crucial in allowing us to identify the local views around a vertex with a tensor product. For more details on the complex and the underlying algebra $A_m$ we refer the reader to \cref{sec:complex}.

\paragraph{Lifted Reed-Solomon local codes.}
Instead of Reed-Solomon codes, we take our local codes $C_e$ to be lifted
Reed-Solomon codes, as in Guo, Kopparty, and Sudan \cite{GKS13}. Let $s$ be a
power of two and $q=s^\ell$ for some constant $\ell$. An \emph{$\F_s$-line} in $\F_q$ is a
set of the form $\{p+\tau\xi:\tau\in\F_s\}$ with $p\in\F_q$ and $\xi\in\F_q^\times$. The lifted
Reed-Solomon code consists of the functions on $\F_q$ whose restriction to every
$\F_s$-line has degree at most $s-3$:
\[
 \Lift_q(\RS_s(s-3))=\bigl\{f:\F_q\to\F_s:\
 \tau\mapsto f(p+\tau\xi)\text{ has degree at most }s-3
 \text{ for all }p\in\F_q,\ \xi\in\F_q^\times\bigr\}.
\]

The advantage of lifted Reed-Solomon codes is that many monomials of high total
degree have low degree on every line. In fact, for any fixed $\ell$, the rate of
$\Lift_q(\RS_s(s-3))$ tends to one as $s$ grows.

\begin{example}[Essentially {\cite[Section~1.2]{GKS13}}]
\label{ex:degree-reduction}
The polynomial $f(x,y)=(xy)^{s/2}$ has total degree $s$, but degree at most $s/2$
on every line in $\F_s^2$. Indeed, the restriction of $xy$ to a line is a quadratic
$a+b\tau+c\tau^2$. Since $s/2$ is a power of two, raising to the power $s/2$ is additive
(Frobenius), and since $\tau^s=\tau$ for $\tau\in\F_s$, the restriction of $f$ is
\[
 (a+b\tau+c\tau^2)^{s/2}=a^{s/2}+b^{s/2}\tau^{s/2}+c^{s/2}\tau^{s}=a^{s/2}+b^{s/2}\tau^{s/2}+c^{s/2}\tau .
\]
\end{example}

Recall that the triangles containing an edge $e$ are parametrized by
$(\alpha,\beta,\gamma)\in\F_q^3$. Under this identification, the local codes of $C_1$, $C_2$,
and $C_3$ are, respectively,
\begin{align*}
 C_{1,e}&=\bigl\{(\alpha,\beta,\gamma)\mapsto f(\alpha):\ f\in\Lift_q(\RS_s(s-3))\bigr\},\\
 C_{2,e}&=\bigl\{(\alpha,\beta,\gamma)\mapsto g(\beta):\ g\in\Lift_q(\RS_s(s-3))\bigr\},\\
 C_{3,e}&=\bigl\{(\alpha,\beta,\gamma)\mapsto H(\alpha,\beta):\ H\in\Lift_q(\RS_s(s-3))\otimes\Lift_q(\RS_s(s-3))\bigr\}.
\end{align*}

Recall that planting Reed-Muller codes in the construction of \cite{DLZ25}
gives only a polylogarithmic lower bound on the dimension of the global code.
We will see that in our case we can in fact plant lifted Reed-Solomon codes instead, which allows our global codes to have constant rate.

\paragraph{Embedding into an affine space.} Just as \cite{DLZ25} embed the triangles of their complex into $\F_q^{9n}$ so that the triangles of every edge form an affine line (\cref{fig:planting}), we may embed the triangles of our complex into the $\F_q$-vector space of $3\times3$ matrices over $A_m$. It turns out that the triangles of an edge $gU_i$ forms the $3$-dimensional affine subspace
\[
 \bigl\{g+g\,uE_{i,i+1}:\ u\in V\bigr\}
 =\bigl\{g+\alpha\,g\,xE_{i,i+1}+\beta\,g\,yE_{i,i+1}+\gamma\,g\,zE_{i,i+1}:\ \alpha,\beta,\gamma\in\F_q\bigr\},
\]
with $(\alpha,\beta,\gamma)$ as the corresponding affine coordinates. This affine structure is in part what allows us to equip the edges with lifted Reed-Solomon codes, which are defined through $\F_s$-lines, and to plant them in the global code. To see the idea behind the planting, consider $C_1$. Since its codewords depend only
on $\alpha$ on each edge, identifying triangles on which codewords have to agree (such
as two triangles of an edge that differ only in their coordinates $\beta$ and $\gamma$)
collapses each of the above three-dimensional affine spaces to a line. Remarkably, if
we fix $i$, start at any point, and follow the lines corresponding to edges whose
triangles form cosets of $U_i$, the set of points we can reach is itself an affine
space of bounded dimension. We can then plant lifted Reed-Solomon codes on these
``blocks'' of bounded dimension. (For more details, see~\cref{sec:rate}.) 

More generally, taking the entries of the coset complex to be from a non-commutative algebra $R$ and then choosing a subspace $V\subseteq R$ gives many different embeddings of coset complexes into $\F_q^{9\dim R}$, in which the triangles of an edge form affine subspaces of dimension $\dim V$, while the relations of $R$ control the geometry of the links and the size of the group. We expect the flexibility of parameters here to have further applications beyond this paper.

\paragraph{Resolving the tension.} We now return to the issues highlighted in
\cref{sec:dlz}. In our codes, the rate, multiplication property and local testability all continue to hold even if the local codes have high degree. In fact, recall that we take our local codes
have degree $s-3$ (close to the maximum possible degree of $s-1$) on every $\F_s$-line. 

\begin{enumerate}
\item \emph{Rate.} Direct dimension counting of constraints still does not give a useful bound on the dimension.\footnote{A codeword of
$C_{1,e}$ depends on only one of the three coordinates, so $\dim C_{1,e}\le q$, while
$|T(e)|=q^3$. With $3N/q^3$ edges, counting gives only
$\dim C_1\ge N-\frac{3N}{q^3}(q^3-q)=N\bigl(\frac3{q^2}-2\bigr)<0$.}
As in \cite{DLZ25}, we plant codewords instead, but we plant lifted
Reed-Solomon codes rather than Reed-Muller codes which as we have seen we intuitively expect to give us many more codewords. (For more details, see \cref{sec:rate}.)

\item \emph{Multiplication.} In \cite{DLZ25}, recall that the multiplication property resulted in an upper bound on the degree of the Reed-Solomon code of $2d < q-1$. In our complex, the triangles on an edge
are parametrized by $(\alpha,\beta,\gamma) \in \mathbb{F}_q^3$, so $C_1$ and $C_2$ can be high degree codes 
\emph{in different coordinates}: on every edge, their codewords are $f(\alpha)$ and $g(\beta)$
with $f,g\in\Lift_q(\RS_s(s-3))$, and the product $f(\alpha)g(\beta)$ lies in $\Lift_q(\RS_s(s-3))\otimes\Lift_q(\RS_s(s-3))$,
the local code of $C_3$.
\item \emph{Local testability.} In the square complexes of \cite{DinurELLM22,PanteleevK22}, the squares at a vertex are
indexed by a grid, and the local view at a vertex is a tensor code. Recall that
the tensor code $C\otimes C'$ consists of the matrices whose rows lie in $C$ and whose
columns lie in $C'$. Tensor codes are well studied and a useful primitive, since
they are (for the most part) robustly testable \cite{BensasonSudan,BV09}. Roughly speaking, this means that a
word far from the tensor code is, on average, also far from the codes on its
rows and columns.

In the complex of \cite{DLZ25}, the triangles at the vertex $K_3$ are indexed by
$(a,b,c)\in\F_q^3$, and the constraints from the two edge types lie on the two families
of lines
\[
 \{(\tau,b,c):\tau\in\F_q\}
 \qquad\text{and}\qquad
 \{(a,\tau,a\tau+c):\tau\in\F_q\}.
\]
The slope of a line of the second family is given by the parameter $a$ on which
the local codewords of the first family depend. This implies in particular the local view is not a tensor code. 

The analysis in \cite{DLZ25} therefore differs from that of \cite{DinurELLM22}: to analyze the testability of the local code, \cite{DLZ25} adapts
the bivariate low-degree test of Polishchuk and Spielman \cite{polishchuk1994nearly}; as the
counterexample above shows, this requires the degree $d$ of their local codes to
be small.

In our complex, the triangles containing an edge are parametrized by three
coordinates $(\alpha,\beta,\gamma)\in\F_q^3$, but the local codewords depend only on $\alpha$ and $\beta$,
and are constant along the third coordinate $\gamma$. We choose the algebra $A_m$ so that the third coordinate $\gamma$ determines the
directions of the lines. More precisely, fix a vertex $v$ and an edge $e$ containing
$v$. Each triangle $t\in T(e)$ lies in exactly one other edge containing $v$, call it $e_t$. We will arrange for the triangles of $e_t$ to form a line whose direction depends only on the $\gamma$-coordinate of $t \in T(e)$. As $\gamma$ ranges over $\F_q$, the lines $e_t$ vary over all possible directions. That is, since no local codeword
depends on $\gamma$, we obtain low-degree constraints along lines of every gradient on
the same function. 

Now, the edges containing a vertex $v=gK_i$ form two families, according to whether
the other endpoint of the edge is a coset of $K_{i+1}$ or of $K_{i+2}$ (indices modulo $3$).
We will show that, after a suitable change of coordinates, the local codes on these
two families constrain disjoint sets of coordinates, akin to the rows and columns of
a grid, which essentially implies that the local view at every vertex is a tensor
code. For more details, see \cref{subsec:tensor}.

The tensor code structure, together with the lifted Reed-Solomon local codes,
affords us a simple local test that rescues us from the earlier tension in parameters. Indeed, we can run the line test of Kaufman and Sudan for
lifted codes \cite{KS08,GKS13}, which queries the $s$ points of a random
$\F_s$-line of $\F_q^2$ and checks that they form a low-degree
polynomial. Combined with the tensor code
structure, this then gives the local testability of the local codes $C_v$.

We can then lift this to global testability by a local-to-global argument as in
\cite{DLZ25}, leveraging the expansion of the coset complex. Note here that the
agreement testability of our local codes depends only on $s$, while the second
largest eigenvalue of the links is about $q^{-1/2}$, so we are not constrained by
the issue of the link eigenvalue being too large as before.
\end{enumerate}

\subsection{Future directions}\label{sec:future}

Quantum LTCs were introduced by Aharonov and Eldar~\cite{AE15} in
connection with the quantum PCP conjecture. Building on the
cubical-complex framework of Dinur, Lin and Vidick~\cite{DLV24},
recent works~\cite{GJ26a,BLN26,CHLT26} obtained constructions of
asymptotically good quantum LTCs. A key ingredient in these works
is the \emph{product expansion} of the local codes (and their duals), which is a notion that strengthens the robust testability of tensor codes~\cite{KP25} that we used here. 

The natural quantum analogue of \cref{q:main} is whether one can
construct good quantum LTCs supporting transversal non-Clifford gates,
such as the CCZ gate which plays a role analogous to the multiplication
property studied here~\cite{GL24}. Very recently, Li, Li, Han and
Liu~\cite{LLHL26} answered this question in the affirmative, using notions such as 
Moore determinants and \v{C}ech cohomology. See also the recent work of Tan and Zhu~\cite{TZ26}, who construct
almost-good quantum LDPC codes with addressable transversal CCZ gates
under a related product expansion conjecture for Reed-Solomon codes.

It would be interesting to obtain a more elementary construction of
such codes on simplicial complexes along the lines of the present
work. Recall that our choice of matrix entries allows us to obtain
local tensor codes compatible with multiplication on a simplicial
coset complex. To generalize this approach to the quantum setting,
there seem to be two main ingredients missing. First, one would need
to generalize our construction to higher dimensions, perhaps by
considering matrix versions of the higher-rank coset complexes of
Kaufman and Oppenheim~\cite{KO18}. Second, while robust testability of tensor products of lifted
Reed-Solomon codes suffices for our purposes in this paper, to obtain quantum LTCs
it is conveibable that one would also like to establish their product expansion. In a
forthcoming manuscript, we will prove the product expansion conjecture
for Reed-Solomon codes of Bafna, Li and Nguyen~\cite[Conjecture~5.6]{BLN26}
and show how to adapt the proof to obtain the same conclusion for lifted Reed-Solomon codes.

\subsection{Organization}

The rest of the paper is organized as follows. \Cref{sec:prelims} collects standard facts
on lifted Reed-Solomon codes, HDXs, and some facts about non-commutative algebras. Then in \Cref{sec:complex} we recall the Kaufman-Oppenheim coset
complexes, define our matrix-entried variant $X_m$ and establish some of their properties. Then, in \Cref{sec:code} we define the HDX code from the local codes of lifted Reed-Solomon codes \cite{GKS13} and prove that the local
codes at vertices are in fact tensor codes. In particular, we will also be able to deduce immediately that our codes have the multiplication property. Finally, we prove \Cref{thm:main} in \Cref{sec:main} with the constant relative distance being established in \Cref{sec:distance}, the constant rate is proven in \Cref{sec:rate} and the constant soundness in \Cref{sec:testing}.

\subsection{Concurrent work}\label{sec:concurrent}

During the preparation of this manuscript, we became aware of the independent
work of Gay and Jeronimo \cite{GJ26b}, who also construct classical
multiplicative LTCs with constant rate, distance, and soundness, and use
them to obtain constant-query PCPs of length $O(n\log n)$ for Circuit-SAT. 
They obtain their classical codes from the arithmetic cubical complexes and
multiplicative sheaves underlying quantum LTCs with transversal non-Clifford
gates~\cite{LLHL26}. In comparison, we construct our HDX codes directly on a variant of the
coset complexes of Kaufman and Oppenheim~\cite{KO18}. In particular, both our construction and its analysis are elementary
and do not require the involved arithmetic and sheaf-theoretic machinery used in \cite{GJ26b}.

\subsection{Acknowledgements}

We are grateful to Mitali Bafna for introducing us to this problem and related techniques. The author is supported by the Computer Science \& Engineering Educators' Endowed Fellowship and the Jonathan Hsieh and Kathleen Ting Endowed Fund.

\section{Preliminaries}\label{sec:prelims}

\subsection{Notation}\label{sec:notation}

Throughout the paper, we let $s=2^h \geq 8$ and $q=s^{64}$. We naturally identify every $\F_q$-vector space as an $\F_s$-vector space. 

For functions $f,g \colon \Omega \to \Sigma$ , we denote by
$\dist(f,g)=\Pr_{\omega\in\Omega}[f(\omega)\ne g(\omega)]$ and $\wt(f)=\dist(f,0)$. For a code $C\subseteq\F^\Omega$, we write $\dist(f,C)=\min_{c\in C}\dist(f,c)$, and
$\delta(C)$ for the relative minimum distance of $C$. For a subset $\Omega'\subseteq\Omega$, we denote
by $f|_{\Omega'}$ the restriction of $f$ to $\Omega'$. The coordinatewise product of two words
is denoted by $\odot$, and $C_1\odot C_2=\{c_1\odot c_2:c_1\in C_1,\ c_2\in C_2\}$. 

Recall also that a linear code $C$ is a \emph{low-density parity-check (LDPC) code}
if it admits a parity-check matrix of bounded row and column weight.

In a graph $G$, we often
write $(u,v) \sim G$ to denote a uniformly random edge with a uniformly
random orientation.

\subsection{Tensor codes}\label{sec:tensor}

\begin{definition}
Let $C_i\subseteq\F^{\Omega_i}$ be linear codes for $i=1,\ldots,r$. For $f:\Omega_1\times\cdots\times\Omega_r\to\F$ and
$i\in[r]$, a \emph{row of $f$ in coordinate $i$} is a restriction of $f$ to a set on which all
coordinates other than the $i$-th are fixed. The \emph{tensor code}
$C_1\otimes\cdots\otimes C_r$ consists of all $f$ whose rows in coordinate $i$ lie in $C_i$, for every
$i\in[r]$.
\end{definition}

\begin{fact}\label{fact:tensor-distance}
$\delta(C_1\otimes\cdots\otimes C_r)\ge\prod_i\delta(C_i)$.
\end{fact}

\begin{definition}
A \emph{$k$-query local corrector} with radius $\tau$ for a code $A\subseteq\F^\Omega$ is a
randomized algorithm that, given $\omega\in\Omega$ and oracle access to a word $f\in\F^\Omega$, queries
$f$ in at most $k$ locations and outputs a symbol of $\F$, such that the following holds.
If $\dist(f,c)\le\tau$ for some $c\in A$, then the output equals $c(\omega)$ with probability at
least $2/3$, and with probability $1$ if $f=c$.
\end{definition}

A useful result is that in a tensor code every codeword whose rows are, on average, close to the corresponding $C_i$ is itself close to the tensor code.

\begin{theorem}[{\cite{BensasonSudan, BV09}}]\label{thm:bv}
Let $A\subseteq\F^{\Omega_1}$ and $B\subseteq\F^{\Omega_2}$ be linear
codes over the same finite field $\F$. Suppose that $A$ has a $k$-query
local corrector with radius $0<\tau\le1$. For $M:\Omega_1\times\Omega_2\to\F$, let $\varepsilon_A$ be the average distance
of a row of $M$ in coordinate $1$ from $A$, and let $\varepsilon_B$ be the average distance of a
row of $M$ in coordinate $2$ from $B$. Then
\[
 \dist(M,A\otimes B)\lesssim\frac{k+1}{\tau\,\delta(B)}\,(\varepsilon_A+\varepsilon_B).
\]
\end{theorem}

\subsection{Lifted Reed-Solomon codes}\label{sec:lifted}

The factors of our tensor codes are lifted Reed-Solomon codes, introduced by Guo,
Kopparty, and Sudan \cite{GKS13}. Let $\RS_s(d)\subseteq\F_s^{\F_s}$ denote the Reed-Solomon code
consisting of the evaluations of polynomials of degree at most $d$. An
\emph{$\F_s$-line} in an $\F_s$-vector space $B$ is a set of the form $\{p+\tau\xi:\tau\in\F_s\}$ with $p\in B$
and $\xi\in B\setminus\{0\}$. For a function $h$ on $B$, we denote by $h|_L$ the function
$\tau\mapsto h(p+\tau\xi)$ on $\F_s$.

\begin{definition}[Lifted Reed-Solomon codes {\cite{GKS13}}]\label{def:lifted}
Let $B$ be a finite-dimensional $\F_s$-vector space and let $d\ge0$. The \emph{lift} of
$\RS_s(d)$ to $B$ is the code
\[
 \Lift_B(\RS_s(d))=\bigl\{f:B\to\F_s\ :\ (\tau\mapsto f(p+\tau\xi))\in\RS_s(d)\text{ for all }p,\xi\in B\bigr\}.
\]
\end{definition}

Note that $\Lift_B(\RS_s(0))$ consists of the constant functions, and that the codes
$\Lift_B(\RS_s(d))$ are invariant under invertible affine $\F_s$-linear maps of $B$.

\begin{lemma}[{\cite{GKS13}}]\label{lem:lifted-distance}
For every $d\le s-3$, we have $\delta(\Lift_B(\RS_s(d)))\ge1/s$.
\end{lemma}

As described in the proof overview, we plan to plant lifted Reed-Solomon codes inside the global code, and in order to use this planting to prove good rate bounds for the global code for this we need that the rate of these lifted codes to be close to one.

\begin{lemma}\label{lem:planted-rate}
For every fixed $d\ge1$, the rate of $C=\Lift_{\F_s^d}(\RS_s(s-3))$
tends to one as $s=2^h$ tends to infinity. 
\end{lemma}
\begin{proof}
By \cite[Section~3.4, Lemma~3.16]{GKS13} with $\varepsilon=h^{-2}$,
the lift of $\RS_s(s-2^{h-c})$ to $\F_s^d$ has rate at least $1-h^{-2}$
for some $c=O_d(\log h)$. For large $h$, we have $s-2^{h-c}\le s-3$,
so the same bound holds for $C$. 
\end{proof}

\paragraph{Line tests.} We now turn to local testability of these lifted codes.  We say that a \emph{$\F_s$-line} in $\mathbb{F}_q^2$ is a set $\{p+\tau u:\tau\in\F_s\}$ with
$p\in \mathbb{F}_q^2$ and $u\in \mathbb{F}_q^2 \setminus\{0\}$. It is \emph{non-vertical} if the first
coordinate of $u$ is nonzero. These are the lines available at a vertex.  The lifted code
$\Lift_{\F_q^2}(\RS_s(d))$ is tested by the line test of Kaufman and Sudan \cite{KS08}: choose a
 uniform $\F_s$-line $L$ and check that $f|_L\in\RS_s(d)$. 

\begin{lemma}\label{lem:admissible}
\leavevmode
\begin{enumerate}
\item Let $d\in\{0,s-3\}$ and $f:\F_q^2\to\F_s$, and let
      \[
       \vartheta=\Pr_{p\in\F_q^2,\ \xi\in\F_q^\times\times\F_q}\bigl[(\tau\mapsto f(p+\tau\xi))\notin\RS_s(d)\bigr].
      \]
      Then $\dist(f,\Lift_{\F_q^2}(\RS_s(d)))\le4s^2\vartheta$.
\item For every $h:\F_q\to\F_s$,
      \[
       \Pr_{p,p'\in\F_q}\bigl[h(p)\ne h(p')\bigr]\le2\,\E_L\bigl[\dist(h|_L,\RS_s(0))\bigr],
      \]
      where $p,p'$ are independent and uniform, and $L$ is a uniform $\F_s$-line in $\F_q$.
\end{enumerate}
\end{lemma}
\begin{proof}
\begin{enumerate}
    \item [(1)] Let $D$ be the distance of $f$ from the code, and let $g$ be a nearest
codeword. By \cite[Theorem~2.9]{KS08} (see also \cite[Proposition~2.10]{GKS13}),
the line test with uniform $p,\xi\in\F_q^2$ rejects $f$ with probability at least $D/(2s^2)$.
This test essentially only uses non-vertical lines. Conditioned on the first
coordinate of $\xi$ being nonzero, it rejects with probability exactly $\vartheta$. The
first coordinate of $\xi$ is zero with probability $1/q$, and on such a line we simply
compare $f$ with $g$. Since $g$ passes every test, the test can reject only if the line
meets a point where $f$ and $g$ disagree. Each of the $s$ points of the line is
uniform, so this happens with probability at most $sD$. That is, conditioning on whether the first coordinate of $\xi$ is zero, we get $\frac{D}{2s^2}
 \le \Pr[\text{the test rejects }f]
 \le \left(1-\frac1q\right)\vartheta+\frac{sD}{q}
 \le \vartheta+\frac{D}{4s^2}$  which rearranges to the desired. 

\item [(2)] Note that we may alternatively sample by first choosing $L$  and
then two distinct uniform points $p,p'$ of $L$. We fix a choice of $L$, and let $c$ be the most frequent
value of $h$ on $L$. Then $h(p)$ and $h(p')$ each differs from $c$ with probability
$\dist(h|_L,\RS_s(0))$ and assuming $h(p)\ne h(p')$, then in fact one of them must differ from $c$ which then gives the desired claim by taking a union bound and averaging over $L$.
\end{enumerate}
\end{proof}

Combining \cref{lem:admissible} with the robustness of tensor codes gives the
following test for the local codes at the vertices of our complex.

\begin{lemma}\label{cor:line-robust}
Let $d_1,\ldots,d_4\in\{0,s-3\}$ and put $\cS=\Lift_{\F_q^2}(\RS_s(d_1))\otimes\cdots\otimes\Lift_{\F_q^2}(\RS_s(d_4))$. For
$f:(\F_q^2)^4\to\F_s$ and $i\in[4]$, let $\vartheta_i$ be the probability that a random row of $f$ in
coordinate $i$ has degree greater than $d_i$ on a random non-vertical $\F_s$-line in that
row. Then
\[
 \dist(f,\cS)\lesssim s^{11}\sum_{i=1}^4\vartheta_i .
\]
\end{lemma}
\begin{proof}
For $i\in[4]$, let $\varepsilon_i$ be the average distance of a row of $f$ in coordinate $i$ from
$\Lift_{\F_q^2}(\RS_s(d_i))$. By \cref{lem:admissible}(1) applied to every row, we have $\varepsilon_i\le4s^2\vartheta_i$, so that it remains to show that
\begin{equation}\label{eq:robust-four}
 \dist(f,\cS)\lesssim s^9\sum_{i=1}^4\varepsilon_i .
\end{equation}

First, we observe that a
codeword of a lifted code can be recovered at any point $p$ by choosing a random
line through $p$ and summing the values at its other points. Indeed, every
$g\in\Lift_{\F_q^2}(\RS_s(d_i))$ has degree at most $s-3$ on every line, and $\sum_{\tau\in\F_s}\tau^j=0$ for $0\le j\le s-3$.
So $\sum_{\tau\in\F_s}g(p+\tau\xi)=0$ for all $p,\xi$, that is, $g(p)=\sum_{\tau\in\F_s^\times}g(p+\tau\xi)$ in characteristic
two. If a codeword is close to $g$, then a random line through $p$ is very likely to
avoid all points where the codeword and $g$ disagree, since each of its other points is
uniform, and then the sum recovers $g(p)$.

The same argument works for a tensor product $A$ of $r\in\{1,2\}$ of the factors, by summing
over a random line in each coordinate:
\[
 F(q_1,\ldots,q_r)=\sum_{\tau\in(\F_s^\times)^r}F(q_1+\tau_1\xi_1,\ \ldots,\ q_r+\tau_r\xi_r)\qquad\text{for all }F\in A.
\]
If $\xi_1,\ldots,\xi_r$ are independent and uniform in $\F_q^2$, then each of the $(s-1)^r$ points on
the right-hand side is uniform in $(\F_q^2)^r$. So if the input is $1/(3s^r)$-close to $F$,
then by the union bound all the queries agree with $F$ with probability at least
$1-(s-1)^r/(3s^r)\ge2/3$, so $A$ has an $(s-1)^r$-query local corrector with radius
$1/(3s^r)$ and $\delta(A)\ge s^{-r}$ by \cref{lem:lifted-distance,fact:tensor-distance}. Now, by
\cref{thm:bv}, if $A$ and $B$ are both tensor products of $r$ of the factors, then it follows that $\dist(M,A\otimes B)\lesssim s^{3r}(\varepsilon_A+\varepsilon_B)$.

Finally, we first pair up coordinates $1,2$ and
coordinates $3,4$. Fix $(q_3,q_4)$. The restriction of $f$ to the remaining
coordinates $(q_1,q_2)$ has as its rows exactly the rows of $f$ in coordinates $1$
and $2$. So, by the bound with $r=1$ and averaging over $(q_3,q_4)$, these
restrictions are on average $O(s^3)(\varepsilon_1+\varepsilon_2)$-close to $\Lift_{\F_q^2}(\RS_s(d_1))\otimes\Lift_{\F_q^2}(\RS_s(d_2))$.
Similarly, the restrictions to $(q_3,q_4)$ are on average $O(s^3)(\varepsilon_3+\varepsilon_4)$-close
to $\Lift_{\F_q^2}(\RS_s(d_3))\otimes\Lift_{\F_q^2}(\RS_s(d_4))$. Now view $f$ as a function on
$(\F_q^2)^2\times(\F_q^2)^2$, whose rows are these restrictions. The bound with $r=2$ then gives
$\dist(f,\cS)\lesssim s^6\cdot s^3\sum_i\varepsilon_i$, which is \eqref{eq:robust-four}.
\end{proof}

\subsection{High-dimensional expanders (HDXs) and their properties}\label{sec:expansion}\label{sec:hdx}

\paragraph{Simplicial complexes.} A pure two-dimensional simplicial complex $X$
consists of a set of vertices $X(0)$ and a collection $X(2)$ of subsets of size
three, called \emph{triangles}. The \emph{edges} $X(1)$ are the subsets of size two
of the triangles. We sometimes omit set brackets and write, for example,
$vxy\in X(2)$ instead of $\{v,x,y\}\in X(2)$. All complexes in this paper are
\emph{$3$-partite}: the vertices are partitioned into three \emph{types}, and every
triangle contains one vertex of each type. We define the \emph{link} of a vertex $v$ to be the graph
$X_v$ whose vertices are the neighbors of $v$ and whose edges are the pairs $xy$ with
$vxy\in X(2)$.

\begin{definition}
The \emph{star} of a vertex or an edge $\sigma$ is the set of triangles containing it,
\[
 T(\sigma)=\{t\in X(2):\ t\supseteq\sigma\}.
\]
\end{definition}

This set is denoted by $X_{+\sigma}(2)$ in \cite{DLZ25}. For a vertex $v$, there is a natural
bijection between the star $T(v)$ and the edges of the link $X_v$, mapping $vxy$ to $xy$,
and between the edges containing $v$ and the vertices of $X_v$. The \emph{skeleton} of $X$
is the graph $(X(0),X(1))$. We say that $X$ is \emph{regular} if every vertex lies in the
same number of triangles, and every edge lies in the same number of triangles.

\paragraph{Expander graphs and HDXs.} A regular graph is a \emph{$\lambda$-one-sided expander} if every
eigenvalue of its normalized adjacency matrix, other than the trivial eigenvalue
$1$, is at most $\lambda$. The following result is standard. 

\begin{lemma}\label{lem:mixing}
Let $(u,v)$ be a uniform oriented edge of a regular $\lambda$-one-sided expander with
vertex set $\Omega$.
\begin{enumerate}
\item For every $F:\Omega\to\mathbb R$, we have $\E F(u)F(v)\le(\E F)^2+\lambda\,\E F^2$.
\item For all $F,G:\Omega\to[0,1]$ with means $a$ and $b$, we have $\E F(u)G(v)\le2ab+\lambda(a+b)$.
\item If $S\subseteq\Omega$ is
      nonempty and $\Pr[v\in S\mid u]\ge\rho$ for every $u\in S$, then $|S|/|\Omega|\ge\rho-\lambda$.
\end{enumerate}
\end{lemma}

\begin{definition}\label{def:hdx}
A regular two-dimensional complex $X$ is a \emph{$\lambda$-one-sided local spectral expander}
if its 1-skeleton and all its links $X_v$, $v\in X(0)$, are $\lambda$-one-sided expanders.
\end{definition}

\begin{theorem}[{\cite{Oppenheim18}}]\label{thm:trickling}
Let $X$ be a regular complex with connected 1-skeleton. If every link is a
$\mu$-one-sided expander with $\mu<1/2$, then the 1-skeleton is a $\mu/(1-\mu)$-one-sided
expander.
\end{theorem}

\paragraph{Sampling in regular complexes.} 

\begin{fact}[Sampling triangles]\label{fact:sampling}
Let $X$ be a regular two-dimensional complex, and let $(v,x,y)$ be a uniform triangle
with its vertices in a uniformly random order. We have
\begin{equation}\label{eq:star-average}
 \dist(f,g)=\E_{e\ni v}\dist\bigl(f|_{T(e)},g|_{T(e)}\bigr).
\end{equation}
\end{fact}

\begin{lemma}\label{lem:edge-moments}
Let $X$ be a regular $\lambda$-one-sided local spectral expander, let $R\subseteq X(1)$, and let
$(v,x,y)$ be as in \cref{fact:sampling}. Let
\[
 B_{vx}=\one[\{v,x\}\in R],\qquad \nu_v=\E[B_{vx}\mid v],\qquad \nu=\E\nu_v=\frac{|R|}{|X(1)|},
\]
and similarly $B_{vy}$ and $B_{xy}$. Thus $\nu_v$ is the fraction of edges containing $v$ that lie in $R$.
Then
\begin{enumerate}
\item $\E[B_{vx}B_{vy}]\le\E[\nu_v^2]+\lambda\nu$, and
\item $\E[\nu_vB_{xy}]\le2\nu^2+4\lambda\nu$.
\end{enumerate}
\end{lemma}
\begin{proof}
For~(1), fix some $v$. Then by symmetry $(x,y)$ is a uniform oriented edge of
$X_v$, and $x'\mapsto B_{vx'}$ is a $\{0,1\}$-valued function on the vertices of $X_v$ with mean $\nu_v$. By \cref{lem:mixing}(1), it follows that $\E[B_{vx}B_{vy}\mid v]\le\nu_v^2+\lambda\nu_v$, and the desired follows after taking another average over $v$.

For~(2), we fix $x$ instead. Again, by symmetry, we have $(v,y)$ is a uniform
oriented edge of $X_x$, and $v'\mapsto\nu_{v'}$ and $y'\mapsto B_{xy'}$ are $[0,1]$-valued functions on its
vertices with means $\bar\nu_x=\E[\nu_v\mid x]$ and $\nu_x$. By \cref{lem:mixing}(2),
\[
 \E[\nu_vB_{xy}\mid x]\le2\bar\nu_x\nu_x+\lambda(\bar\nu_x+\nu_x).
\]
Next, we take another average over $x$. Since $\E\bar\nu_x=\E\nu_x=\nu$ and $\E[\bar\nu_x\nu_x]=\E[\nu_v\nu_x]$, where $(v,x)$ is a uniform
oriented edge of the 1-skeleton, by applying \cref{lem:mixing}(1) in the 1-skeleton gives
\[
 \E[\nu_vB_{xy}]\le2\,\E[\nu_v\nu_x]+2\lambda\nu\underset{\E\nu_v^2\le\E\nu_v=\nu}{\le}2(\nu^2+\lambda\nu)+2\lambda\nu=2\nu^2+4\lambda\nu .\qedhere
\]
\end{proof}

\subsection{Primer on non-commutative algebra}\label{subsec:non-commutative}
\label{sec:primer}\label{sec:elementary-matrices}

The entries of the matrices in our complexes lie in a non-commutative algebra. An \emph{$\F_q$-algebra} $R$ is an $\F_q$-vector space with bilinear associative multiplication and a unit $1$. An example is the algebra of $k\times k$ matrices
over $\F_q$.

\paragraph{Words and free algebras.} Fix letters $x_1,\ldots,x_k$. A \emph{word} is a finite
sequence of letters, including the empty word, which we identify with $1$. The \emph{free
algebra} $\F_q\langle x_1,\ldots,x_k\rangle$ is the $\F_q$-vector space with the words as a basis, in which
the product of two words is their concatenation, extended bilinearly. A word $u$
is a \emph{subword} of a word $w$ if $w=w_1uw_2$ for some words $w_1,w_2$.

Every algebra generated by $k$ elements is a quotient of the free algebra by a
two-sided ideal, so we may describe an algebra by generators and relations. For more details on generating algebras by quotients of words, see \cite{Ber78}.

\begin{lemma}[{\cite{Ber78}}]\label{lem:monomial}
Let $\cF$ be a set of words in $x_1,\ldots,x_k$, and let $R=\F_q\langle x_1,\ldots,x_k\rangle/(\cF)$ be the
quotient by the two-sided ideal generated by $\cF$. The words that have no subword
in $\cF$ form a basis of $R$. The product of two such words is their concatenation
if it has no subword in $\cF$, and $0$ otherwise.
\end{lemma}

\paragraph{Matrices over an algebra.} Let $E_{ij}$ be the matrix units,
read indices in $\{1,2,3\}$ modulo three, and for $u\in R$ and $i\ne j$ let
$e_{ij}(u)=I+uE_{ij}$. We also write
\[
 M(A,B,C)=\begin{bmatrix}1&A&C\\0&1&B\\0&0&1\end{bmatrix}=I+AE_{12}+BE_{23}+CE_{13}.
\]

\begin{fact}\label{fact:elementary}
For $u,v,u'\in R$, distinct $i,j,k$, and $[g,h]=ghg^{-1}h^{-1}$, we have
\begin{enumerate}
\item $e_{ij}(u)e_{ij}(u')=e_{ij}(u+u')$,
\item $[e_{ij}(u),e_{jk}(v)]=e_{ik}(uv)$,
\item conjugation by the cyclic permutation matrix maps $e_{ij}(u)$ to $e_{i+1,j+1}(u)$,
\item $M(A,B,C)M(A',B',C')=M(A+A',\ B+B',\ C+C'+AB')$.
\end{enumerate}
\end{fact}

The next two lemmas are standard consequences of
\cref{fact:elementary}.

\begin{lemma}\label{lem:root-words}
Let $V'\subseteq R$ be a subspace, and let $V'^{\,\ell}$ be the span of the
products of $\ell$ elements of $V'$. Every element of the group generated by
$\{e_{i,i+1}(u):u\in V',\ i=1,2,3\}$ has the form
$I+\sum_{i=1}^3\sum_{\ell\ge1}c_{i,\ell}E_{i,i+\ell}$ with $c_{i,\ell}\in V'^{\,\ell}$.
\end{lemma}

\begin{lemma}\label{lem:powers}
For $c\in R$, let $J_c=\langle e_{i,i+1}(\sigma c):\sigma\in\F_q,\ i=1,2,3\rangle$.
Then $e_{12}(\sigma c^n)\in J_c$ for all $\sigma\in\F_q$ and positive $n\equiv1\pmod3$. In
particular, $|J_c|\ge q^{\dim\Span\{c,c^4,c^7,\ldots\}}$.
\end{lemma}
\begin{proof}
By \cref{fact:elementary}(2), $e_{32}(c^2)=[e_{31}(c),e_{12}(c)]$ and $\bigl[[e_{12}(\sigma c^n),e_{23}(c)],e_{32}(c^2)\bigr]
 =e_{12}(\sigma c^{n+3})$. Now, repeated applications \cref{fact:elementary}(1) allows us to recover $\Span\{c,c^4,c^7,\ldots\}$.
\end{proof}

\section{Kaufman-Oppenheim coset complexes with matrix coefficients}\label{sec:complex}

Our complexes have the same architecture as the coset complexes of Kaufman and
Oppenheim \cite{KO18}, but their matrix entries lie in a non-commutative
algebra. In \cref{sec:the-complex} we recall the construction of coset
complexes and describe the triangles around a vertex. In
\cref{sec:requirements} we derive the properties that the algebra should have
for our codes, and in \cref{sec:algebra} we construct an algebra $A_m$ with these
properties. Finally, in \cref{sec:Xm} we show that the resulting complexes $X_m$ are
high-dimensional expanders.

\subsection{Coset complexes}\label{sec:the-complex}

We begin by recalling the coset complex construction of \cite{KO18}, electing to present it in a general form. Let $R$ be a
finite-dimensional associative unital $\F_q$-algebra, and let $V\subseteq R$ be an
$\F_q$-subspace. For $i\in\{1,2,3\}$, let
\[
 U_i=\{e_{i,i+1}(u):u\in V\},\qquad
 K_i=\langle U_j:j\ne i\rangle,\qquad G=\langle U_1,U_2,U_3\rangle.
\]
The vertices of type $i$ of the complex $X(R,V)$ are given by the left cosets of $K_i$ in $G$,
and the triangles are given by the sets $\{gK_1,gK_2,gK_3\}$ for $g\in G$.

All links are isomorphic to the link of $K_3$, by left translation and cyclic
permutation of the indices, so we describe this link. Let
$W=\Span_{\F_q}\{uv:u,v\in V\}$. The following lemma is standard; see \cite{KO18}, and
\cite{HS24} for the case of polynomial entries.

\begin{lemma}\label{lem:vertex-groups}
\leavevmode
\begin{enumerate}
\item $K_3=\{M(A,B,C):A,B\in V,\ C\in W\}$, and similarly for $K_1,K_2$ by cyclically
      permuting the indices.
\item $K_j\cap K_k=U_i$ for $\{i,j,k\}=\{1,2,3\}$, and $K_1\cap K_2\cap K_3=\{I\}$.
\item The left cosets of $U_1$ and $U_2$ in $K_3$ have unique representatives of the
      form $M(0,B,Q_1)$ and $M(A,0,Q_2)$, respectively, and two such cosets intersect
      if and only if
      \begin{equation}\label{eq:link-equation}
        Q_1-Q_2=AB.
      \end{equation}
\end{enumerate}
\end{lemma}

By part~(2), each triangle $\{gK_1,gK_2,gK_3\}$ determines $g$, so we identify the
triangles with the elements of $G$. We say that the edge $e=\{gK_j,gK_k\}$ has \emph{type}
$i$, where $i\notin\{j,k\}$. The triangles containing $e$ are
\[
 T(e)=g(K_j\cap K_k)=gU_i=\{g\,e_{i,i+1}(u):u\in V\}.
\]
In particular, the edges of types $1$ and $2$ containing $K_3$ are the cosets of $U_1$
and $U_2$ in $K_3$. By part~(3), the link of $K_3$ is the bipartite graph on two copies
of $V\times W$ in which $(B,Q_1)$ is adjacent to $(A,Q_2)$ if and only if
\eqref{eq:link-equation} holds. A triangle at $K_3$ is an edge of this link, so it
is described by $(A,B,Q_1,Q_2)$ satisfying \eqref{eq:link-equation}. Moving along an
edge of type $1$ keeps $(B,Q_1)$ fixed and changes $A$, and moving along an edge of type
$2$ keeps $(A,Q_2)$ fixed and changes $B$.

\subsection{Motivation for the algebra and its relations}\label{sec:requirements}

Let $x,y,z\in R$, and let $V$ be their span. Recall that the triangles containing an
edge $e=gU_i$ are the elements $g\,e_{i,i+1}(u)$ with $u\in V$. Writing $u=\alpha x+\beta y+\gamma z$, we
may therefore parametrize these triangles by the coordinates $(\alpha,\beta,\gamma)\in\F_q^3$. As
explained in the proof overview (see \cref{sec:overview-ours}), our codes will
use only the first two coordinates $\alpha$ and $\beta$, and the third coordinate $\gamma$ plays an
auxiliary role, essentially to ensure that the constraints from the edges at a
vertex occur along lines in all directions. It remains to choose the algebra $R$,
or more precisely, the relations satisfied by $x,y,z$ in $R$. These relations
determine the products of elements of $V$, which govern both adjacency in the link
of a vertex, given by \eqref{eq:link-equation}, and the size of the group $G$. We
first derive the properties that $R$ should have, and then construct an algebra
$A_m$ with these properties (to skip to the exact definition, see \cref{def:algebra}).

\paragraph{Local tensor codes.} We would like the local code at $K_3$ to be a tensor
product of lifted Reed-Solomon codes on $\F_q^2$. For this to be the case, we need to
impose polynomial constraints along lines of every direction in $\F_q$. As mentioned in
the proof overview, we will equip the local views with auxiliary coordinates that
determine these directions and on which none of the codes depends.

To that end, we write $A=\alpha_1x+\beta_1y+az$ and $B=\alpha_2x+\beta_2y+bz$. Along an edge of
type~$1$, the elements $B$ and $Q_1$ are fixed and $A$ ranges over $V$, so by
\eqref{eq:link-equation}, $Q_2=Q_1-AB$ is an affine function of $(\alpha_1,\beta_1,a)$. We would
like this function to depend on $\alpha_1$ and $\beta_1$ only through lines whose gradient is
the auxiliary coordinate $b$ of $B$ (and symmetrically, along an edge of type~$2$, on
$\alpha_2$ and $\beta_2$ only through lines of gradient $a$). So every term of $AB$ should be the
product of $\alpha_1$ or $\beta_1$ with $b$, or of $\alpha_2$ or $\beta_2$ with $a$. Since
\[
 AB=\alpha_1\alpha_2\,x^2+\alpha_1\beta_2\,xy+\beta_1\alpha_2\,yx+\beta_1\beta_2\,y^2+ab\,z^2
   +b\alpha_1\,xz+b\beta_1\,yz+a\alpha_2\,zx+a\beta_2\,zy,
\]
we should set $x^2=xy=yx=y^2=z^2=0$. We also require $xz,yz,zx,zy$ to be linearly
independent, so that they form a basis of $W$, and in this basis
\begin{equation}\label{eq:product}
 AB=b\alpha_1\,xz+b\beta_1\,yz+a\alpha_2\,zx+a\beta_2\,zy.
\end{equation}
For $Q\in W$, write $(Q)_{xz},(Q)_{yz},(Q)_{zx},(Q)_{zy}$ for its coordinates in this basis.
Along an edge of type~$1$, the $xz$-coordinate of $Q_2$ is $(Q_1)_{xz}-b\alpha_1$, so the points
$(\alpha_1,(Q_2)_{xz})$ lie on a line of gradient $-b$. The linear independence ensures that
the codes do not depend on the auxiliary coordinate. Indeed, suppose that $zx=xz$ (the
other cases are analogous). Then the $xz$-coordinate of $Q_2$ would be
$(Q_1)_{xz}-b\alpha_1-a\alpha_2$, and whenever $\alpha_2\ne0$, two triangles of an edge of type~$1$
that differ only in the auxiliary coordinate would have different values of this
coordinate.

All in all, the reasoning above suggests that we should index the triangles at $K_3$
by $(q_1,q_2,q_3,q_4;a,b)$, where
\begin{equation}\label{eq:four-planes}
 \begin{aligned}
 q_1&=(\alpha_1,(Q_2)_{xz}),&\qquad q_2&=(\beta_1,(Q_2)_{yz}),\\
 q_3&=(\alpha_2,(Q_1)_{zx}),& q_4&=(\beta_2,(Q_1)_{zy}).
 \end{aligned}
\end{equation}

So far, we have given a heuristic for why these relations in the algebra should make
the local views tensor product codes, with constraints along lines of every direction
that support lifted Reed-Solomon codes. We make this precise in \cref{thm:star}, where
we formally show that the local code at $K_3$ is a tensor product of four lifted
Reed-Solomon codes.

\paragraph{Rate and block length.}
Since a codeword of $C_1$ depends only on $\alpha$ on each edge, it is
invariant under right multiplication by the generators of
\[
 J_x=\langle e_{i,i+1}(\beta y+\gamma z):
          i\in\{1,2,3\},\ \beta,\gamma\in\F_q\rangle.
\]
That is, it is constant on each left coset of $J_x$ (\cref{lem:repetition-group}),
and so we have $\dim C_1\le |G|/|J_x|$. In particular, in order for $C_1$ to have constant
rate, it follows that $|J_x|$ must be bounded. Similarly, we also need $|J_y|$
to be bounded, where $J_y$ is defined by interchanging the roles of $x$ and $y$.

By \cref{lem:root-words}, applied with $V'=\Span\{y,z\}$, every element of $J_x$ is
$I$ plus a matrix whose entries lie in the span of the words in $y$ and $z$. So if
these words span a space of dimension $D_x$, then $|J_x|\le q^{9D_x}$. Hence, for fixed $q$,
it suffices that the words in $y,z$, and likewise the words in $x,z$, span spaces of
bounded dimension. We also need $|G|$ to grow, since this is the block length.

\begin{remark}[Why the algebra must be non-commutative]\label{rem:commutative}
As an aside, the tension between rate and growing block length already necessitates that we work with a non-commutative algebra, since if $|J_x|$ and $|J_y|$ are bounded then it follows that $|G|$ must be bounded as well. Indeed, suppose
that $x,y,z$ commute and that $|J_x|,|J_y|\le q^r$. For each $c\in\{x,y,z\}$, the elements
$e_{i,i+1}(\sigma c)$ with $i\in\{1,2,3\}$ and $\sigma\in\F_q$ all lie in one of these two groups, so by
\cref{lem:powers}, the $r+1$ elements $c,c^4,\ldots,c^{3r+1}$ are linearly dependent, so each of $x,y,z$ satisfies a monic polynomial of degree at most $k=3r+1$. By
commutativity, the subalgebra of $R$ generated by $x,y,z$ is therefore spanned by
the monomials $x^iy^jz^\ell$ with $0\le i,j,\ell<k$, and so has dimension at most $k^3$. By
\cref{lem:root-words}, every element of $G$ is determined by nine elements of
this subalgebra, so we get bounded $|G|\le q^{9k^3}$ no matter how large we take $R$ to be.
\end{remark}

\subsection{Constructing the algebra $A_m$}\label{sec:algebra}

In this subsection, we construct a non-commutative algebra $A_m$ with the
properties described in \cref{sec:requirements}. We define $A_m$ as the quotient of
the free algebra $\F_q\langle x,y,z\rangle$ by a two-sided ideal generated by words. By
\cref{lem:monomial}, the words that do not contain any of these generating
words as a subword then form a basis of $A_m$ i.e. to determine the algebra it suffices to
decide which words are set to zero.

Recall that we needed to take $x^2=xy=yx=y^2=z^2=0$ i.e. in a nonzero
word, the letters need to alternate between $z$ and a letter from $\{x,y\}$:
\begin{equation}\label{eq:square}
    z\,\square\,z\,\square\,z\cdots,\qquad \square\in\{x,y\}.
\end{equation}

The relations so far allow arbitrarily long words in $y,z$ alone,
for instance $(zy)^n$. 
Suppose that some word of length $n$ in $y,z$ is nonzero, and let
$c=y+z$. For every $1\le i\le n$, the prefix of length $i$ is also
nonzero and appears as a basis word in the expansion of $c^i$. Hence
$c,c^2,\ldots,c^n$ are nonzero and, being of different degrees, distinct.
Since $c$ is a linear combination of $y,z$, every generator of $J_c$
belongs to $J_x$. By \cref{lem:powers}, $J_x$ therefore contains
\[
 e_{12}(c),\ e_{12}(c^4),\ e_{12}(c^7),\ \ldots\,,
\]
which are distinct as long as the exponent is at most $n$. It follows
that as $n$ grows, $|J_x|$ grows and the rate of $C_1$ tends to zero. 

The relations $x^2=xy=yx=y^2=z^2=0$ alone do not give constant rate, because they
allow arbitrarily long nonzero words in $y$ and $z$, such as $(zy)^n$, and every such
word could cause $|J_x|$ to grow. More precisely, we claim that if some word of length $n$ in $y$ and $z$ is
nonzero, then $|J_x|\ge q^{\lceil n/3\rceil}$. Recall from the previous subsection that $\dim C_1\le|G|/|J_x|$, and so the rate of $C_1$ then tends to zero as $n$ grows.

To see this, let $c=y+z$. Since $c$ is a linear combination of $y$ and $z$, the
generators of the group $J_c$ of \cref{lem:powers} are generators of $J_x$, so
$J_c\subseteq J_x$. For each $i\ge1$, the element $c^i$ is the sum of all words of length $i$
in $y$ and $z$. Every prefix of a nonzero word is nonzero, so $c^i\ne0$ for $1\le i\le n$.
Moreover, these powers are linearly independent, since they are sums of words
of different lengths. By \cref{lem:powers},
\[
 |J_x|\ge|J_c|\ge q^{\dim\Span\{c,c^4,c^7,\ldots\}}\ge q^{\lceil n/3\rceil},
\]
since there are $\lceil n/3\rceil$ integers $1\le i\le n$ with $i\equiv1\pmod3$.

Thus, for $C_1$ to have constant rate, every sufficiently long nonzero
word must contain $x$, and similarly for $C_2$ and $y$. We therefore
set $xzx=yzy=0$, so that the $\square$'s in \eqref{eq:square} alternate between $x$ and $y$.
Finally, to obtain a finite-dimensional
algebra, we set all words of length $m$ to zero.

\begin{definition}\label{def:algebra}
For $m\ge3$, let $I_m$ be the two-sided ideal of $\F_q\langle x,y,z\rangle$ generated by
$x^2,xy,yx,y^2,z^2,xzx,yzy$ and all words of length $m$. We define
\[
 A_m=\F_q\langle x,y,z\rangle/I_m,\qquad V=\Span_{\F_q}\{x,y,z\}.
\]
\end{definition}

We call a word \emph{allowed} if it is a subword of the periodic sequence
\[
 w_\infty=\cdots zxzy\,zxzy\,zxzy\cdots .
\]

\begin{lemma}\label{lem:algebra}
\leavevmode
\begin{enumerate}
\item The allowed words of length less than $m$, including the empty word,
      form a basis of $A_m$. The product of two basis words is their
      concatenation if it belongs to this basis, and zero otherwise.
\item $W=\Span\{uv:u,v\in V\}$ has basis $xz,yz,zx,zy$, and products
      of elements of $V$ are given by \eqref{eq:product}. The only
      nonempty allowed words omitting $x$ are $y,z,yz,zy,zyz$, and
      similarly with $x$ and $y$ interchanged.
\end{enumerate}
\end{lemma}
\begin{proof}
Part~(1) follows from the discussion above and \cref{lem:monomial}.
For~(2), note that $xz,yz,zx,zy$ are precisely the subwords of length
two in $w_\infty$, and that consecutive occurrences of $x$ are
separated by $zyz$.
\end{proof}

\begin{lemma}[Matrix realization of $A_m$]\label{lem:matrix-model}
Let $\mu_{ij}$ be the $4\times4$ matrix units over $\F_q[t]/(t^m)$.
The assignment
\[
 x\mapsto t\mu_{41},\qquad y\mapsto t\mu_{23},\qquad
 z\mapsto t(\mu_{12}+\mu_{34})
\]
extends to an embedding of $\F_q$-algebras
$A_m\hookrightarrow M_4(\F_q[t]/(t^m))$.
\end{lemma}
\begin{proof}
The words are precisely the labels of walks on the directed cycle
\[
 1\xrightarrow{\ z\ }2\xrightarrow{\ y\ }3\xrightarrow{\ z\ }4\xrightarrow{\ x\ }1.
\]
The image of a word of length $n$ has $(i,j)$ entry $t^n$ if the word
labels a walk from $i$ to $j$, and zero otherwise, and in particular the defining
relations of $A_m$ are satisfied.

It remains to show that the images of the words corresponding to a basis of \cref{lem:algebra}
are linearly independent over $\F_q$. This follows because words of different lengths correspond to
different powers of $t$, and because of the walk interpretation we have that distinct words of the same length have
disjoint supports since the starting vertex determines the walk.
\end{proof}
\subsection{The complexes \texorpdfstring{$X_m$}{X\_m}}\label{sec:Xm}

For $m\ge3$, let $X_m=X(A_m,V)$ and write $G_m$ for the corresponding
group. It's not difficult to see that $X_m$ is regular of degree $D=2q^7$.

\begin{proposition}\label{prop:structure}
\leavevmode
\begin{enumerate}
\item $X_m$ is a $\lambda$-one-sided local spectral expander
      (\cref{def:hdx}) with $\lambda=1/(\sqrt q-1)=1/(s^{32}-1)$.
\item $N\ge q^{\lceil(m-1)/3\rceil}$. In particular, $N\to\infty$
      as $m\to\infty$.
\end{enumerate}
\end{proposition}
\begin{proof}
For~(1), the 1-skeleton is connected since the $U_i$ generate $G_m$,
and all the links are isomorphic. Thus, by \cref{thm:trickling}, it
suffices to show that the second eigenvalue of the link of $K_3$ is
at most $1/\sqrt q$.

Recall that this link is the coset graph of $U_1,U_2$ in
$K_3=\langle U_1,U_2\rangle$. As in Kaufman and Oppenheim \cite{KO18},
the key observation is that $U_1,U_2$ are copies of the $\F_q$-vector
space $V$ and their commutator $[e_{12}(A),e_{23}(B)]=e_{13}(AB)$
is central in $K_3$ and $\F_q$-bilinear. Since every proper subspace
of $V$ has index at least $q$, the desired bound follows from
\cite[Theorem~4.6 of the full version]{KO18} and
\cite[Corollary~4.7]{EJZ10}.

For~(2), let $c=x+y+z$. For each $n<m$, since $c^n$ is the sum of the
allowed words of length $n$, it follows these powers are nonzero and linearly
independent by \cref{lem:algebra} and so
\cref{lem:powers} in turn shows that $N\ge |J_c|\ge q^{\lceil(m-1)/3\rceil}$, as desired.
\end{proof}

\section{Local codes}\label{sec:code}
\subsection{Definitions and the multiplication property}\label{sec:codes-def}

We recall the definition of HDX codes \cite[Definition~1.2 and
Section~2.4]{DLZ25}, using the stars $T(\sigma)$ of \cref{sec:expansion}.

\begin{definition}[HDX code {\cite[Definition~1.2]{DLZ25}}]\label{def:hdx-code}
Let $X$ be a two-dimensional simplicial complex, and for every edge $e\in X(1)$ let
$C_e\subseteq\F_s^{T(e)}$ be a linear code, the \emph{local code} on $e$. The HDX code
is
\begin{equation}\label{eq:HDXcode}
 C=\bigl\{f\in\F_s^{X(2)}\ :\ \forall e\in X(1),\ f|_{T(e)}\in C_e\bigr\}.
\end{equation}
For $v\in X(0)$, the \emph{local code at $v$} is
$C_v=\{f\in\F_s^{T(v)}:\forall e\in X(1)\text{ with }e\ni v,\ f|_{T(e)}\in C_e\}$, and for
$f\in\F_s^{X(2)}$, the restriction $f|_{T(v)}$ is the \emph{local view} of $f$ at $v$.
\end{definition}

Here $\F_s^{T(e)}$ is the space of functions $T(e)\to\F_s$, so no ordering of $T(e)$
is needed. To define Reed-Solomon-type local codes, we identify $T(e)$ with an
affine space, as in \cite[Section~3]{DLZ25}.

\begin{definition}\label{def:edge-chart}
An edge $e$ of type $i$ of $X_m$ corresponds to a coset $gU_i$, and the triangles
$T(e)$ containing $e$ are identified with the affine space $\F_q^3$ by
\begin{equation}\label{eq:edge-chart}
 \phi_{e,g}:\F_q^3\to T(e),\qquad (\alpha,\beta,\gamma)\mapsto g\,e_{i,i+1}(\alpha x+\beta y+\gamma z).
\end{equation}
\end{definition}

The map $\phi_{e,g}$ is a bijection, because $e_{i,i+1}(u)e_{i,i+1}(u')=e_{i,i+1}(u+u')$
(\cref{fact:elementary}) and $x,y,z$ are linearly independent in $A_m$
(\cref{lem:algebra}(1)). Two representatives of the same coset differ by an
element of $U_i$, and
\[
 \phi_{e,\,g\,e_{i,i+1}(\alpha_0x+\beta_0y+\gamma_0z)}(\alpha,\beta,\gamma)=\phi_{e,g}(\alpha+\alpha_0,\ \beta+\beta_0,\ \gamma+\gamma_0),
\]
so the identification of $T(e)$ with $\F_q^3$ is well defined up to a translation.
Since all our local codes are invariant under translations, this suffices.

\begin{definition}\label{def:codes}
Let $\{X_m\}_m$ be the complexes of \cref{sec:Xm}, and let $d_\alpha,d_\beta,d_\gamma\ge0$. For an edge
$e$ of type $i$ with coset representative $g$, let
\begin{equation}\label{eq:local-code-edge}
 C_{e,d_\alpha,d_\beta,d_\gamma}=\Bigl\{f\in\F_s^{T(e)}\ :\ f\circ\phi_{e,g}\in
 \Lift_q(\RS_s(d_\alpha))\otimes\Lift_q(\RS_s(d_\beta))\otimes\Lift_q(\RS_s(d_\gamma))\Bigr\}.
\end{equation}
Equivalently, $h=f\circ\phi_{e,g}$ satisfies the following: for every fixed $(\beta,\gamma)$ and all
$\alpha_0,\xi\in\F_q$, the function $\tau\mapsto h(\alpha_0+\tau\xi,\beta,\gamma)$ on $\F_s$ is a polynomial of
degree at most $d_\alpha$, and similarly in $\beta$ and in $\gamma$. For each $m$, the
corresponding HDX code, in the sense of \eqref{eq:HDXcode}, is
\[
 C_{m,d_\alpha,d_\beta,d_\gamma}=\bigl\{f:X_m(2)\to\F_s\ :\ \forall e\in X_m(1),\ f|_{T(e)}\in C_{e,d_\alpha,d_\beta,d_\gamma}\bigr\}.
\]
Throughout the rest of the paper we take
\[
 C_1=C_{m,s-3,0,0},\qquad C_2=C_{m,0,s-3,0},\qquad
 C_3=C_{m,s-3,s-3,0}.
\]
We call $C_1,C_2$ the \emph{input codes} and $C_3$ the \emph{output code}.
For each $j$, we denote the local code on $e$ by $C_{j,e}$ and the
degree bounds in $\alpha,\beta$ by $d_j^\alpha,d_j^\beta$, respectively.
\end{definition}

Recall that $\Lift_q(\RS_s(0))$ consists of the constant functions.
Thus, identifying $T(e)$ with $\F_q^3$ via $\phi_{e,g}$, we have
\[
 \begin{aligned}
 C_{1,e}&=\bigl\{(\alpha,\beta,\gamma)\mapsto f(\alpha):f\in\Lift_q(\RS_s(s-3))\bigr\},\\
 C_{2,e}&=\bigl\{(\alpha,\beta,\gamma)\mapsto g(\beta):g\in\Lift_q(\RS_s(s-3))\bigr\},\\
 C_{3,e}&=\bigl\{(\alpha,\beta,\gamma)\mapsto H(\alpha,\beta):
                       H\in\Lift_q(\RS_s(s-3))\otimes\Lift_q(\RS_s(s-3))\bigr\}.
 \end{aligned}
\]
In particular, $C_1,C_2\subseteq C_3$, and \cref{lem:lifted-distance,fact:tensor-distance}
give
\begin{equation}\label{eq:edge-distance}
 \delta(C_{1,e}),\ \delta(C_{2,e})\ge s^{-1},\qquad
 \delta(C_{3,e})\ge s^{-2}=\delta.
\end{equation}

\begin{proposition}[Multiplication]\label{prop:multiplication}
$C_1\odot C_2\subseteq C_3$.
\end{proposition}
\begin{proof}
By \eqref{eq:HDXcode} it suffices to check multiplication on each edge,
as in \cite[Section~3]{DLZ25}. This follows immediately since for
$f,g\in\Lift_q(\RS_s(s-3))$, the function
$(\alpha,\beta)\mapsto f(\alpha)g(\beta)$ belongs to
$\Lift_q(\RS_s(s-3))\otimes\Lift_q(\RS_s(s-3))$.
\end{proof}

\begin{proposition}[Transitivity]\label{rem:translations}
The action of $G_m$ on the coordinates by left multiplication is transitive
and preserves each of $C_1,C_2,C_3$. Moreover, $C_1$ and $C_2$ are equivalent
up to a permutation of the coordinates. In particular, $\dim C_1=\dim C_2$.
\end{proposition}

\begin{proof}
The property of transitivity essentially follows from the fact that we identify the triangles of $X_m$ with
the elements of $G_m$. Indeed, to show that left multiplication by $h\in G_m$
preserves each code, note that it sends an edge $e=gU_i$ to $he=hgU_i$
and, by \eqref{eq:edge-chart}, we have $h\phi_{e,g}(\alpha,\beta,\gamma)
 =hg\,e_{i,i+1}(\alpha x+\beta y+\gamma z)
 =\phi_{he,hg}(\alpha,\beta,\gamma)$. Similarly, conjugation
by the cyclic permutation matrix preserves each code by
\cref{fact:elementary}(3).

Finally, since the relations defining $A_m$ are symmetric in $x$ and $y$,
exchanging $x$ and $y$ induces an automorphism of $A_m$ and hence an automorphism of $G_m$. This interchanges $\alpha$
and $\beta$ in the parametrization of the triangles on every edge, and
so interchanges $C_1$ and $C_2$.
\end{proof}

\begin{remark}[Common information set]\label{rem:information-set}
Recall that an \emph{information set} for a linear code $C\subseteq\F_s^N$
is a set $I$ of coordinates such that the restriction map $C\to\F_s^I$
is a bijection. A consequence of \cref{rem:translations} is that $C_1$ and $C_2$ in fact have a common information
set $I$ of size $k$ (which is also another way of certifying that the multiplication property of the codes is genuinely non-trivial). 

To show this common information set property, let $S$ be any subset of the coordinates and write
$r_j(S)=\dim(C_j|_S)$ for $j=1,2$. Fix an information set $I_j$ of
$C_j$. Every translate $hI_j$ is again an information set, so we can
prescribe the values on $S\cap hI_j$ arbitrarily. Consequently, we have
\begin{equation}\label{eq:bound}
    r_j(S)\ge \E_{h\in G_m}|S\cap hI_j|=\frac{k|S|}{N},
\end{equation}
where the equality follows since, by transitivity, each coordinate
belongs to a uniform translate with probability $k/N$.

Now, $r_j(S)$ is the rank of the columns indexed by $S$ in a generator
matrix of $C_j$. By Edmonds' matroid intersection theorem~\cite{Edmonds70},
there is a set of $k$ coordinates indexing linearly independent columns
in both generator matrices provided that for every $S\subseteq G_m$, $ r_1(S)+r_2(G_m\setminus S)\ge k$. This follows immediately by \eqref{eq:bound} to $S$ and its
complement. This set of $k$ coordinates is then a common information
set, which can be found in polynomial time \cite{Schrijver03}.
\end{remark}

\subsection{Local codes at a vertex are tensor codes}\label{subsec:tensor}

For $v\in X_m(0)$, let $C_{j,v}\subseteq\F_s^{T(v)}$ be the local code of $C_j$ at $v$
(\cref{def:hdx-code}),
\[
 C_{j,v}=\bigl\{f\in\F_s^{T(v)}\ :\ \forall e\ni v,\ f|_{T(e)}\in C_{j,e}\bigr\}.
\]
Every edge contains a vertex, so
\begin{equation}\label{eq:tanner}
 C_j=\bigl\{w:\ w|_{T(v)}\in C_{j,v}\ \text{for every vertex }v\bigr\}.
\end{equation}

\begin{theorem}[Local tensor codes]\label{thm:star}
For every vertex $v$ of $X_m$ there is a bijection
$\psi_v:T(v)\to(\F_q^2)^4\times\F_q^2$, written $\psi_v(t)=(q_1,q_2,q_3,q_4;a,b)$, such that for
$j=1,2,3$,
\[
 C_{j,v}=\bigl\{F\circ\psi_v\ :\ F\in\cS_j\bigr\},\qquad
 \cS_j=\Lift_{\F_q^2}(\RS_s(d_j^\alpha))\otimes\Lift_{\F_q^2}(\RS_s(d_j^\beta))\otimes\Lift_{\F_q^2}(\RS_s(d_j^\alpha))\otimes\Lift_{\F_q^2}(\RS_s(d_j^\beta)),
\]
where a function $F$ of $(q_1,q_2,q_3,q_4)$ is regarded as a function on
$(\F_q^2)^4\times\F_q^2$ that does not depend on $(a,b)$.
\end{theorem}

For instance, $\cS_3=\Lift_{\F_q^2}(\RS_s(s-3))^{\otimes4}$, and $\cS_1$ is $\Lift_{\F_q^2}(\RS_s(s-3))\otimes\Lift_{\F_q^2}(\RS_s(s-3))$ in
$(q_1,q_3)$ and constant in $(q_2,q_4)$. We will prove that $\psi_v$ has the following
explicit form. Let $v$ have type $k$. The two edges containing $v$ and a triangle
$t\in T(v)$ have types $k+1$ and $k+2$, and they are $tU_{k+1}$ and $tU_{k+2}$. If
$\psi_v(t)=(q_1,q_2,q_3,q_4;a,b)$, then for all $(\alpha,\beta,\gamma)\in\F_q^3$,
\begin{equation}\label{eq:chart-moves}
\begin{aligned}
 \psi_v\bigl(t\,e_{k+1,k+2}(\alpha x+\beta y+\gamma z)\bigr)&=\bigl(q_1+\alpha(1,-b),\ q_2+\beta(1,-b),\ q_3,\ q_4;\ a+\gamma,\ b\bigr),\\
 \psi_v\bigl(t\,e_{k+2,k}(\alpha x+\beta y+\gamma z)\bigr)&=\bigl(q_1,\ q_2,\ q_3+\alpha(1,a),\ q_4+\beta(1,a);\ a,\ b+\gamma\bigr).
\end{aligned}
\end{equation}

\begin{proof}[Proof of \cref{thm:star}]
By symmetry, we may assume WLOG that $v=K_3$, and also (see \cref{lem:vertex-groups}(1) and \cref{lem:algebra}(2)) every
triangle in $T(v)$ can be identified by a matrix $M(A,B,C)$ with
\[
 A=\alpha_1x+\beta_1y+az,\qquad
 B=\alpha_2x+\beta_2y+bz \quad\text{and}\quad
 C=c_{zx}\,zx+c_{xz}\,xz+c_{zy}\,zy+c_{yz}\,yz.
\]
We define the bijection $\psi_v\colon T(v)\to(\F_q^2)^4\times\F_q^2$ by
\[ 
 \psi_v(M(A,B,C))
 =\bigl((\alpha_1,c_{xz}-\alpha_1b),\
        (\beta_1,c_{yz}-\beta_1b),\
        (\alpha_2,c_{zx}),\
        (\beta_2,c_{zy});\ a,b\bigr).
\]

\emph{The form \eqref{eq:chart-moves}.} By \cref{fact:elementary}(4), we have that right
multiplication by $e_{12}(u)$ replaces $A$ by $A+u$, and right multiplication by
$e_{23}(u)$ replaces $(B,C)$ by $(B+u,\ C+Au)$. For $u=\alpha x+\beta y+\gamma z$,
\eqref{eq:product} gives $Au=a\alpha\,zx+\alpha_1\gamma\,xz+a\beta\,zy+\beta_1\gamma\,yz$. That is, $e_{12}(u)$ adds $(\alpha,\beta,\gamma)$ to $(\alpha_1,\beta_1,a)$ and fixes $b$ and $C$, which gives the first
part of \eqref{eq:chart-moves}. Similarly, we can show the second part of \eqref{eq:chart-moves}.

\emph{The local codes.} Let $F\in\cS_j$. By \eqref{eq:chart-moves}, the restriction of
$F\circ\psi_v$ to the edge $tU_1$, in the coordinates $\phi_{tU_1,t}$ of this edge, is
$(\alpha,\beta,\gamma)\mapsto F(q_1+\alpha(1,-b),\ q_2+\beta(1,-b),\ q_3,\ q_4)$. It does not depend on $\gamma$. Consider an $\F_s$-line in the coordinate $\alpha$ of the edge $tU_1$. By \eqref{eq:chart-moves},
the restriction of $F\circ\psi_v$ to this line is the restriction of a row of $F$ in
coordinate $1$ to an $\F_s$-line of $\F_q^2$, and hence it has degree at most $d_j^\alpha$.
Similarly, its restriction to an $\F_s$-line in the coordinate $\beta$ has degree at most
$d_j^\beta$. Moreover, moving in the coordinate $\gamma$ of $tU_1$ changes only $a$, on which
$F\circ\psi_v$ does not depend. That is, the restriction of $F\circ\psi_v$ to $tU_1$ lies in $C_{j,tU_1}$.
The same argument applies to $tU_2$, and therefore $F\circ\psi_v\in C_{j,v}$.

Conversely, let $S\in C_{j,v}$. The restriction of $S$ to every edge does not depend on
the coordinate $\gamma$. By \eqref{eq:chart-moves}, moving in $\gamma$ changes only $a$ in an
edge of type $1$, and only $b$ in an edge of type $2$. Hence $S$ does not depend on $a$
or $b$, so $S=F\circ\psi_v$ for some function $F$ of $(q_1,q_2,q_3,q_4)$. Fix $q_2,q_3,q_4$, and let $\{p+\tau\xi(1,c):\tau\in\F_s\}$ be a
non-vertical $\F_s$-line in the first coordinate. Take a triangle $t$ with
$\psi_v(t)=(p,q_2,q_3,q_4;a,-c)$ for any $a$. By the first line of \eqref{eq:chart-moves},
the triangles $t\,e_{12}(\tau\xi x)$, $\tau\in\F_s$, lie in the edge $tU_1$, form an $\F_s$-line in its
coordinate $\alpha$, and have first coordinates $p+\tau\xi(1,c)$. Since $S|_{T(tU_1)}\in C_{j,tU_1}$,
the function $F$ has degree at most $d_j^\alpha$ on this line. By
\cref{lem:admissible}, the rows of $F$ in coordinate $1$ lie in
$\Lift_{\F_q^2}(\RS_s(d_j^\alpha))$. The other coordinates are treated in the same way, so
$F\in\cS_j$.
\end{proof}

\section{Proof of the main theorem}\label{sec:main}

We begin by deducing \cref{thm:main} from each of the following results, whose proofs we defer to the subsequent subsections. 

\begin{proposition}\label{prop:distance}
If $\lambda<\delta/2$, every $C_j$ has relative distance at least
$\Delta_0=\delta(\delta-\lambda)(\delta-2\lambda)$.
\end{proposition}

\begin{proposition}\label{prop:rate}
Let $J_x$ be the group of \cref{lem:repetition-group} below. Then $|J_x|\le q^{15}$, and
\[
 \dim C_1=\dim C_2=(1-o(1))\,\frac{N}{|J_x|}.
\]
In particular, $\dim C_j\ge3N/(4q^{15})$ for $j=1,2,3$ and all sufficiently large $s$.
\end{proposition}

\begin{definition}[Line tester]\label{def:line-tester}
Upon receiving a word $w\in\F_s^{X_m(2)}$, the \emph{line tester} for $C$ picks a uniform
edge $e\in X_m(1)$ with a coset representative $g$, a uniform direction $r\in\{\alpha,\beta,\gamma\}$, and
a uniform $\F_s$-line $L=\{\ell(\tau):\tau\in\F_s\}$ in direction $r$.\footnote{For $r=\alpha$ for example this means
$\ell(\tau)=(\alpha_0+\tau\xi,\beta_0,\gamma_0)$ with $(\alpha_0,\beta_0,\gamma_0)\in\F_q^3$ and $\xi\in\F_q^\times$ uniform, and
similarly for $\beta$ and $\gamma$.} It queries $w$ on the $s$ triangles $\phi_{e,g}(L)$, and it accepts
if and only if
\[
 w|_L:=\bigl(w(\phi_{e,g}(\ell(\tau)))\bigr)_{\tau\in\F_s}\in\RS_s(d_\mu).
\]
\end{definition}
\begin{proposition}\label{prop:soundness}
For each $i\in\{1,2,3\}$ and every sufficiently large $s$, the code $C_i$ is an
$(s,1,\rho(\cdot))$-locally testable code (see \cref{def:ltc}) with the line tester and
$\rho(\varepsilon)=\operatorname{poly}(s)\cdot\varepsilon$.

\end{proposition}
\begin{proof}[Proof of \cref{thm:main}]
Fix a sufficiently large power of two $s$ and let $m$ tend to infinity.
By \cref{prop:structure}(2), the block length $N=|G_m| \to \infty$.

Multiplication and transitivity follow from
\cref{prop:multiplication,rem:translations}, respectively, and the
rate bound follows from \cref{prop:rate}. Furthermore, since
$\lambda=(s^{32}-1)^{-1}<\delta/2$, we obtain the desired bound on the
relative distance by \cref{prop:distance}.

It remains to verify the parameters for local testability. By
applying \cref{cor:line-robust} in the proof of \cref{lem:vertex-test}
gives a loss of $O(s\cdot s^{11})=O(s^{12})$. Hence, by
\cref{thm:local-agreement}, we can set $P=O(s^{12}/\delta)=O(s^{14})$. In particular, $\lambda P=O(s^{-18})=o(\delta)$, so the hypothesis
$\lambda P\le c_0\delta$ of \cref{lem:gap} holds for sufficiently
large $s$, which we claim allows us to apply \cref{prop:soundness}. Indeed, in both
cases of its proof, letting $\varepsilon$ denote the rejection
probability of the line tester, we obtain $\dist(w,C_j)\le O(P^2/\delta)\varepsilon
              =O(s^{30})\varepsilon
              \le s^{31}\varepsilon$, as desired.
\end{proof}

\subsection{Distance}\label{sec:distance}

In this subsection we prove \cref{prop:distance}. As in the case of expander codes \cite{SipserS94} and cubical-complex LTCs \cite{DinurELLM22,dinur2023good},
the distance of the global code is obtained from the distance of the local codes and expansion of the links and 1-skeleton.

\begin{proof}[Proof of \cref{prop:distance}]
Fix $0 \neq c\in C_j$, and let $V'$ be the set of vertices $v$ with
$c|_{\stars(v)}\ne0$. For $v\in V'$, let $S_v$ be the set of neighbors $x$ of $v$ with
$c|_{T(vx)}\ne0$.

Fix $v\in V'$ and consider the link $X_v$. For each $x\in S_v$, the
triangles $vxy\in T(vx)$ are in bijection with the neighbors $y$ of $x$
in $X_v$. By \eqref{eq:edge-distance}, at least a $\delta$ fraction of
these triangles satisfy $c(vxy)\ne0$, in which case $y\in S_v$. That is,
every $x\in S_v$ has at least a $\delta$ fraction of its neighbors in
$S_v$ and finally by \cref{lem:mixing}(3) for $X_v$, we get
$|S_v|/D\ge\delta-\lambda$.

Since $S_v\subseteq V'$, it follows that every $v\in V'$ has at least a $(\delta-\lambda)$
fraction of its neighbors in $V'$. By \cref{lem:mixing}(3) again,
but this time to the $1$-skeleton, we get $|V'|/|X_m(0)|\ge\delta-2\lambda$.

Now, for each $v\in V'$, averaging over the edges containing $v$
as in \eqref{eq:star-average} gives
\[
 \wt(c|_{\stars(v)})=\E_{x\sim v}\wt(c|_{T(vx)})
 \ge \frac{|S_v|}{D}\delta\ge(\delta-\lambda)\delta.
\]
Finally, taking another average but this time over all vertices, we obtain
$\wt(c)\ge(\delta-2\lambda)(\delta-\lambda)\delta$, as desired.
\end{proof}

\subsection{Rate}\label{sec:rate}

In this subsection we prove \cref{prop:rate}. Since interchanging $x$ and $y$ is an automorphism of $A_m$ that swaps $C_1$ with $C_2$, and $C_1\subseteq C_3$, it suffices therefore to just bound $\dim C_1$.

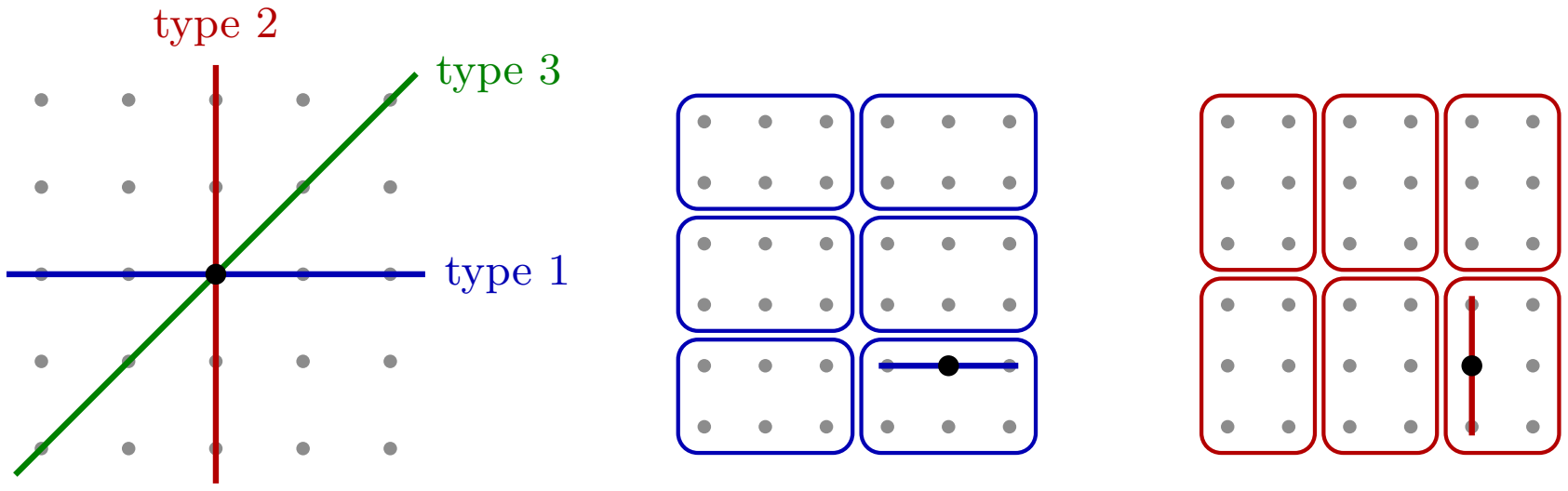
\begin{figure}[htbp]
\centering
\begin{tikzpicture}[scale=0.62]
 \foreach \i in {0,...,4} \foreach \j in {0,...,4}
   \fill[black!45] (\i,\j) circle (2.2pt);
 \draw[very thick,blue!70!black] (-0.4,2)--(4.4,2)
   node[right] {\small type $1$};
 \draw[very thick,red!70!black] (2,-0.4)--(2,4.4)
   node[above] {\small type $2$};
 \draw[very thick,green!50!black] (-0.3,-0.3)--(4.3,4.3)
   node[right] {\small type $3$};
 \fill (2,2) circle (3.4pt);
 \node at (2,-1.3) {(a) planting in $\F_5^2$};
 \foreach \dx in {7.6,13.6}{
   \begin{scope}[shift={(\dx,0.25)}]
    \foreach \i in {0,...,5} \foreach \j in {0,...,5}
      \fill[black!45] (0.7*\i,0.7*\j) circle (2.2pt);
   \end{scope}
 }
 \begin{scope}[shift={(7.6,0.25)}]
  \foreach \a in {0,1} \foreach \b in {0,1,2}
    \draw[blue!70!black,thick,rounded corners=4pt]
      (2.1*\a-0.3,1.4*\b-0.3) rectangle (2.1*\a+1.7,1.4*\b+1.0);
  \draw[very thick,blue!70!black] (2.0,0.7)--(3.6,0.7);
  \fill (2.8,0.7) circle (3.4pt);
  \node at (1.75,-1.55) {(b) blocks of type $1$};
 \end{scope}
 \begin{scope}[shift={(13.6,0.25)}]
  \foreach \a in {0,1,2} \foreach \b in {0,1}
    \draw[red!70!black,thick,rounded corners=4pt]
      (1.4*\a-0.3,2.1*\b-0.3) rectangle (1.4*\a+1.0,2.1*\b+1.7);
  \draw[very thick,red!70!black] (2.8,-0.1)--(2.8,1.5);
  \fill (2.8,0.7) circle (3.4pt);
  \node at (1.75,-1.55) {(c) blocks of type $2$};
 \end{scope}
\end{tikzpicture}
\caption{In our setting, for each type $i$ the set $K\cong G_m/J_x$
is partitioned into blocks, each an affine space, and every edge of type $i$
(highlighted) is a line in a block of type $i$.}\label{fig:planting-blocks}
\end{figure}

\paragraph{Overview.} Let $w:G_m\to\mathbb F_s$ be a labeling of the triangles of $X_m$. Then recall that $w\in C_1$ iff on each each edge $gU_i$ the function $(\alpha, \beta, \gamma) \mapsto w(ge_{i,i+1}(\alpha x + \beta y + \gamma z))$
\begin{enumerate}
\item[(a)] does not depend on $\beta$ and $\gamma$, and
\item[(b)] lies in $\Lift_q(\RS_s(s-3))$ as a function of $\alpha$.
\end{enumerate}
Condition~(a) is really a symmetry condition that tells us $w$ is constant on the cosets of a
bounded subgroup $J_x$ (\cref{lem:repetition-group}). This gives the upper bound
$\dim C_1\le N/|J_x|$, and reduces the problem to functions on the set $G_m/J_x$ of
cosets. For condition~(b), we plant lifted Reed-Solomon codes, as outlined in
\cref{sec:overview}. We identify the cosets with a set $K$ of matrices
(\cref{lem:coset-model}) such that, for each edge type $i$, the set $K$ is
partitioned into affine spaces of bounded dimension, the \emph{blocks of type
$i$}, and every edge of type $i$ is a line in one block (\cref{lem:blocks}). Planting
a lifted code on every block of type $i$ satisfies~(b) for the edges of type $i$ since lifted codes have rate
$1-o(1)$ and then we can just take an intersection over the three types (see \cref{fig:planting-blocks} for an illustration).

\paragraph{Condition (a): repetition code.} We first show that condition~(a) is
equivalent to invariance under a subgroup of bounded size.

\begin{lemma}\label{lem:repetition-group}
Let $J_x=\langle e_{i,i+1}(\beta y+\gamma z):\beta,\gamma\in\F_q,\ i=1,2,3\rangle$. A word on $G_m$ depends only on the
coordinate $\alpha$ on every edge if and only if it is constant on the left cosets of
$J_x$. Moreover, $|J_x|\le q^{15}$.
\end{lemma}
\begin{proof}
By \cref{fact:elementary}(1), the triangle with coordinates $(\alpha,\beta,\gamma)$ on the edge $gU_i$ is
\[
 g\,e_{i,i+1}(\alpha x+\beta y+\gamma z)=g\,e_{i,i+1}(\alpha x)\cdot e_{i,i+1}(\beta y+\gamma z).
\]
Consequently, a word $w$ depends only on $\alpha$ on every edge iff $w(th)=w(t)$ for every
triangle $t$ and every generator $h$ of $J_x$ i.e. iff $w$ is constant on
the left cosets of $J_x$.

For the bound on $|J_x|$, by \cref{lem:root-words} every $h\in J_x$ is of the form $I+M$, where
the entry of $M$ in position $(i,i+\ell)$ is a linear combination of words of length $\ell$
in $y$ and $z$. By \cref{lem:algebra}(2), the only nonzero such words are $y,z,zy,yz$,
and $zyz$. Consequently, $|J_x| \leq q^{15}$.
\end{proof}

\paragraph{Condition (b): identifying the cosets with affine subspaces.} 

Dinur, Liu, and Zhang~\cite[Section~3.3]{DLZ25} embed the triangles
of their complex into a vector space so that the triangles containing
each edge form an affine line. In our setting, condition~(a) allows
us to view $w$ as a function on $G_m/J_x$. We seek an analogous
embedding
\[
    \iota\colon G_m/J_x \hookrightarrow \operatorname{Mat}_3(A_m)
\]
such that, for every edge $gU_i$, the set
$\{\iota(guJ_x):u\in U_i\}$ is an affine line over $\F_q$.

First, observe that setting $x=0$
in $A_m$ respects all the defining relations of the algebra. Applying
this substitution to each entry of a matrix gives rise to a group homomorphism
\[
 \pi\colon G_m\to J_x,\qquad
 \pi\bigl(e_{i,i+1}(\alpha x+\beta y+\gamma z)\bigr)
 =e_{i,i+1}(\beta y+\gamma z).
\]
Since $\pi$ fixes every generator of $J_x$, it is the identity on
$J_x$. In particular, every coset $gJ_x$ contains a unique element
of $K:=\ker\pi$ via $g\pi(g)^{-1}$, giving rise to a bijection
\[
 \iota\colon G_m/J_x\to K,\qquad gJ_x\mapsto g\pi(g)^{-1}.
\]

We next study what the set of triangles containing some given edge looks like under
this identification. For each type $i$, we write $N_i=xE_{i,i+1}$
so that $e_{i,i+1}(\alpha x)=I+\alpha N_i$.

\begin{lemma}\label{lem:coset-model}
Each $g\in G_m$ can be written uniquely as $g=kh$ with $k\in K$ and $h = \pi(g)\in J_x$ . As such $\iota(gJ_x)=g\,\pi(g)^{-1}$ is a bijection $\iota:G_m/J_x\to K$, and $|K|=N/|J_x|$.
Moreover, for each type $i$, if $g=kh$ then for $D=hN_ih^{-1}\ne0$, we have
\begin{equation}\label{eq:rate-embedding}
 \iota\bigl(g\,e_{i,i+1}(\alpha x+\beta y+\gamma z)J_x\bigr)=k\,(I+\alpha D)\qquad\text{for all }\alpha,\beta,\gamma\in\F_q,
\end{equation}
\end{lemma}
\begin{proof}
Since $\pi$ is the identity on $J_x$, we have $K\cap J_x=\{I\}$, and $g\pi(g)^{-1}\in K$ which shows the claimed
existence and uniqueness. For \eqref{eq:rate-embedding}, by \cref{fact:elementary}(1),
\[
 g\,e_{i,i+1}(\alpha x+\beta y+\gamma z)=kh\,e_{i,i+1}(\alpha x)\,e_{i,i+1}(\beta y+\gamma z)
 =k(I+\alpha D)\cdot h\,e_{i,i+1}(\beta y+\gamma z).
\]
Here $I+\alpha D=h\,e_{i,i+1}(\alpha x)h^{-1}$ lies in $K$, since $\pi(e_{i,i+1}(\alpha x))=I$, and $h\,e_{i,i+1}(\beta y+\gamma z)$
lies in $J_x$.
Finally, $D\ne0$ since $N_i\ne0$ and $h$ is invertible.
\end{proof}

By \eqref{eq:rate-embedding}, the triangles of an edge of type $i$ essentially correspond to the points of the affine line $\{k+\alpha\,kD:\alpha\in\F_q\}$ in the
$\F_q$-vector space of $3\times3$ matrices over $A_m$. We group these lines into blocks as follows.

\begin{lemma}\label{lem:blocks}
For each type $i$, let $\cV_i=\Span_{\F_q}\{hN_ih^{-1}:h\in J_x\}$. Then $\dim_{\F_q}\cV_i=O(1)$ and
the $I+\cV_i$ is a subgroup of $K$. Its left cosets
\[
 k(I+\cV_i)=k+k\cV_i,\qquad k\in K,
\]
which we call the \emph{blocks of type $i$}, are affine $\F_q$-spaces of dimension $\dim\cV_i$ that partition $K$, and $\iota$ maps every edge of type $i$ to a line in a block.
\end{lemma}
\begin{proof}
\emph{($\cV_i$ is small, and products in $\cV_i$ vanish).} By \cref{lem:root-words}, every entry
of $hN_ih^{-1}$ is a linear combination of words of the form $pxr$, where $p$ and $r$ are
words in $y$ and $z$. By \cref{lem:algebra}, in every nonzero word the letters
around each $x$ are of the form $\cdots zyz\,x\,zyz\cdots$. Consequently, it must be that $p$ is one of the four suffixes of $zyz$,
and $r$ is one of its four prefixes. The lengths of $p$ and $r$ determine both the word
$pxr$ and its position in the matrix and so $\dim\cV_i\le16$.

Next, we consider the product of two such words and note that any two occurrences of $x$ are a multiple of three letters apart. On the
other hand, consecutive occurrences of $x$ in a word are exactly four
letters apart. This then shows that $nn'=0$ for all $n,n'\in\cV_i$ and so we get 
\begin{equation}\label{eq:block-rules}
 (I+n)(I+n')=I+n+n'\qquad(n,n'\in\cV_i).
\end{equation}
In particular, $I+\cV_i$ is closed under products and
inverses and is also generated by $I+\alpha hN_ih^{-1}=h\,e_{i,i+1}(\alpha x)h^{-1}$ which lie
in $G_m \cap K$. Consequently, $I+\cV_i$ is precisely the subgroup of $K$ generated
by the matrices $I+\alpha D_{i,h}$, for $\alpha\in\F_q$ and
$h\in J_x$. Furthermore, its left cosets $ k(I+\cV_i)=k+k\cV_i$ partition $K$ into affine spaces, as desired.

\emph{(Block structure.)} Each coset $k(I+\cV_i)=k+k\cV_i$ is an affine space of dimension $\dim\cV_i$, since
left multiplication by $k$ is injective. By \eqref{eq:rate-embedding}, an edge of
type $i$ is mapped onto the line $k+\F_q\,kD$ for some $D\in\cV_i$ inside the block of $k$.
\end{proof}

\paragraph{Planting.} We now prove \cref{prop:rate} by showing a lower bound
$\dim C_1$ through explicitly exhibiting many linearly independent codewords. Recall that by
\cref{lem:blocks}, every block is an affine $\F_q$-space of dimension $O(1)$ and it is in particular a $\F_s$-space of dimension $O(1)$. We
equip each block $B$ with the lifted code $\Lift_B(\RS_s(s-3))$ i.e. all functions $f:B\to\F_s$ that have degree at most $s-3$
on every $\F_s$-line in $B$.

\begin{proof}[Proof of \cref{prop:rate}]
The bound on $|J_x|$ is given by \cref{lem:repetition-group}. By the same lemma,
every word of $C_1$ is constant on the left cosets of $J_x$, so
$\dim C_1\le|G_m/J_x|=N/|J_x|$.

For the lower bound, for each type $i$ let
\[
 \cP_i=\bigl\{\Phi:K\to\F_s\ :\ \Phi|_B\in\Lift_B(\RS_s(s-3))\text{ for every block $B$ of type }i\bigr\}.
\]
The blocks of type $i$ partition $K$, and their dimensions over $\F_s$ take only
finitely many values. Applying \cref{lem:planted-rate} to each of these values
gives $\codim\cP_i\le o(1)\cdot|K|$.

Let $\Phi\in\cP_1\cap\cP_2\cap\cP_3$, and define $w(g)=\Phi(\iota(gJ_x))$. Then $w$ is constant on the left
cosets of $J_x$, so it satisfies condition~(a). Let $e$ be an edge of type $i$. By
\eqref{eq:rate-embedding}, the restriction of $w$ to $e$, as a function of $\alpha$, is the
restriction of $\Phi$ to the line $\{k+\alpha\,kD:\alpha\in\F_q\}$ in a block of type $i$. The map
$\alpha\mapsto k+\alpha\,kD$ sends $\F_s$-lines of $\F_q$ to $\F_s$-lines of the block, and $\Phi$ has degree at
most $s-3$ on these lines. Hence $w$ satisfies condition~(b), and $w\in C_1$. Since $\iota$ is a
bijection, the map $\Phi\mapsto w$ is injective. Therefore
\[
 \dim C_1\ge|K|-\sum_{i=1}^3\codim\cP_i\ge(1-o(1))\,|K|=(1-o(1))\,\frac N{|J_x|}.
\]
Finally, $\dim C_2=\dim C_1$ and $\dim C_3\ge\dim C_1$, and $(1-o(1))N/|J_x|\ge3N/(4q^{15})$ for
all sufficiently large $s$.
\end{proof}

\subsection{Local testability}\label{sec:testing}

Throughout this section we fix $j\in\{1,2,3\}$. We drop the index $j$ and let $C=C_j$, $C_e=C_{j,e}$,
$C_v=C_{j,v}$, and $(d_\alpha,d_\beta,d_\gamma)=(d_j^\alpha,d_j^\beta,0)$. Recall that by \cref{def:codes}, a word $h\in\F_s^{T(e)}$
lies in the local code $C_e$ iff in the coordinates $\phi_{e,g}$ of
\eqref{eq:edge-chart}, its restriction to every $\F_s$-line in the coordinate
direction $r\in\{\alpha,\beta,\gamma\}$ has degree at most $d_r$.

We now prove \cref{prop:soundness}. As in \cite{DinurELLM22,DLZ25},
the proof has a local step and a local-to-global step. We state the two lemmas and deduce \cref{prop:soundness} before proving them.

\paragraph{The local step.}
We recall the definition of agreement testability from
\cite[Definition~2.11]{DLZ25}. Given a collection of local views
$z_e\in C_e$, one for each edge $e\ni v$, every triangle $t\in T(v)$
receives two values, one from each of its two edges $e,e'$ containing $v$.
We denote the fraction of triangles on which these values disagree by
\[
 \eta=\Pr_{t\in T(v)}[z_e(t)\ne z_{e'}(t)].
\]

\begin{definition}[Agreement testability of the local code]\label{def:agreement}
Let $\rho:\mathbb R_{\ge0}\to\mathbb R_{\ge0}$ be a strictly increasing
function, and let $\epsilon>0$. The local code $C_v$ is
\emph{$(\epsilon,\rho(\cdot))$-agreement testable} if, for every such
collection with $\eta<\epsilon$, there exists $S\in C_v$ such that
\[
 \Pr_{e\ni v}\bigl[z_e\ne S|_{T(e)}\bigr]\le\rho(\eta).
\]
\end{definition}

\begin{lemma}\label{thm:local-agreement}
Let $\delta=s^{-2}$. There is a $\kappa\ge1$ with $\kappa=O(s^{14})$ such that for every $v\in X_m(0)$ the following hold.
\begin{enumerate}
\item If the line tester, with $e$ chosen uniformly among the edges
      containing $v$, rejects $h\in\F_s^{T(v)}$ with probability
      $\varepsilon_v$, then $\dist(h,C_v)\le\delta \kappa\varepsilon_v$.
\item The local code $C_v$ is $(1,\rho_0(\cdot))$-agreement testable
      with $\rho_0(\eta)=\kappa\eta$.
\end{enumerate}
\end{lemma}

\paragraph{The global step.}
The next lemma applies to any regular two-dimensional complex $X$
and any HDX code on $X$ as in \cref{def:hdx-code}. As in \cite[Section~5.2]{DLZ25}, we work with a collection of local
views $\{w_v\in C_v:v\in X(0)\}$, and we let
\[
 R=\bigl\{uv\in X(1):\ w_u|_{T(uv)}\ne w_v|_{T(uv)}\bigr\}
\]
be the set of edges on which the local views disagree. We call the edges of $R$
\emph{bad}, and write $\nu=|R|/|X(1)|$ for their fraction.

\begin{lemma}[Local correction]\label{lem:gap}
Let $X$ be a regular two-dimensional complex that is a $\lambda$-one-sided local spectral
expander (\cref{def:hdx}). Suppose we are given codes $C_e\subseteq\F_s^{T(e)}$ with relative
minimum distance at least $\delta$ for each edge $e\in X(1)$, and that every local code $C_v$ is
$(1,\rho_0(\cdot))$-agreement testable with $\rho_0(\eta)=\kappa\eta$ for some $\kappa\ge1$. Let $\{w_v\in C_v\}$ be a
collection of local views with
\[
 \nu>0\qquad\text{and}\qquad \kappa(\nu+\lambda)\le\delta/32 .
\]
Then there is a vertex $v$ and a choice $w_v'\in C_v$ such that replacing $w_v$ by $w_v'$
decreases the fraction of bad edges containing $v$ by at least $\delta/4$.
\end{lemma}

\begin{proof}[Proof of \cref{prop:soundness}]
Suppose the line tester rejects $w$ with probability $\varepsilon$. The proof has three
steps, as in \cite{DinurELLM22,DLZ25}. First, we replace the local view of $w$ at every
vertex by a nearest codeword of the local code. Since the local codes are
locally testable, this changes little, and the new local views disagree on few
edges. Second, we run the local correction algorithm, which by \cref{lem:gap}
turns these local views into a codeword $c\in C$ while changing few of them. Third,
we bound $\dist(w,c)$.

Recall that $X_m$ is a regular $\lambda$-one-sided local spectral expander with
$\lambda=(s^{32}-1)^{-1}$ (see \cref{prop:structure}), that the local codes on edges have relative
distance at least $\delta=s^{-2}$ (see \cref{eq:edge-distance}), and that the local codes at
vertices are agreement testable with a parameter $\kappa=\operatorname{poly}(s)$
(see \cref{thm:local-agreement}). Since $\kappa=O(s^{14})$, we have $\kappa\lambda\le\delta/64$ for
sufficiently large $s$.

\emph{Step 1. Bounding the fraction of bad edges.} For every vertex $v$, let $w_v$ be a codeword of
$C_v$ nearest to $w|_{T(v)}$. A uniform edge containing a uniform vertex is a uniform
edge (\cref{fact:sampling}), so the line tester at a uniform vertex rejects $w$
with probability $\varepsilon$ on average. Hence, by \cref{thm:local-agreement}(1),
\begin{equation}\label{eq:sound-local}
 \E_v\dist\bigl(w|_{T(v)},w_v\bigr)\le\operatorname{poly}(s)\cdot\varepsilon .
\end{equation}
Consequently, few edges are bad. Indeed, if an edge $vx$ is bad, then $w_v$ and $w_x$
disagree on at least a $\delta$ fraction of $T(vx)$ and on each of these triangles at least
one of them disagrees with $w$. Taking an average over a uniform triangle, the fraction $\nu$ of bad edges satisfies
\begin{equation}\label{eq:sound-bad}
\delta\nu\le2\,\E_v\dist\bigl(w|_{T(v)},w_v\bigr)\le\operatorname{poly}(s)\cdot\varepsilon .
\end{equation}
If $\kappa\nu>\delta/64$, then $\varepsilon\ge1/\operatorname{poly}(s)$ by \eqref{eq:sound-bad}, and the claim holds trivially
since $\dist(w,C)\le1$. As such, we may assume that $\kappa\nu\le\delta/64$.

\emph{Step 2. Obtaining a global codeword by changing few local views.} Starting from $\{w_v\}$, we apply the following local correction algorithm that changes the local view at one vertex so as to decrease
the number of bad edges at each step.

\vspace{0.5em}
\noindent
{\bf Local correction algorithm.} While some edge is bad, choose a vertex $v$ and
$w_v'\in C_v$ as in \cref{lem:gap}, and replace $w_v$ by $w_v'$.
\vspace{0.5em}

Since only the edges containing $v$ can change their status, every step decreases
the number of bad edges by at least $\delta\sigma/4$, where $\sigma$ is the number of edges at a
vertex. In particular, $\nu$ never increases, so $\kappa(\nu+\lambda)\le\delta/32$ and \cref{lem:gap}
applies at every step. Consequently, the algorithm stops with no bad edges after at most
$\nu|X_m(1)|/(\delta\sigma/4)=2\nu|X_m(0)|/\delta$ steps. At that point, the local views agree on every
triangle, so setting $c(t)=w_v(t)$ for any vertex $v$ of $t$ gives a codeword $c\in C$ with
$c|_{T(v)}=w_v$ for every $v$, by \eqref{eq:tanner}.

\emph{Step 3. Bounding the distance of $w$ from the resulting codeword.} Each step changes one local view, so $c|_{T(v)}$ differs from
the initial local view at $v$ for at most a $2\nu/\delta$ fraction of the vertices. A
uniform triangle in the star of a uniform vertex is a uniform triangle
(\cref{fact:sampling}), so by \eqref{eq:sound-local} and \eqref{eq:sound-bad},
\[
 \dist(w,c)\le\E_v\dist\bigl(w|_{T(v)},w_v\bigr)+\Pr_v\bigl[c|_{T(v)}\ne w_v\bigr]
 \le\operatorname{poly}(s)\cdot\varepsilon+\frac{2\nu}\delta\le\operatorname{poly}(s)\cdot\varepsilon. \qedhere
\]
\end{proof}
\subsubsection{Testability of the local code at a vertex}\label{sec:local-agreement}

In this subsection, we prove \cref{thm:local-agreement}. Fix a vertex $v$ and let $h\in\F_s^{T(v)}$. Next, we choose a random edge $e$
containing $v$ and then choose $r$ and $L$ as in the line tester. We define
\[
 \eta_v(h)=\E_{e,r,L}\bigl[\dist(h|_L,\RS_s(d_r))\bigr]
\]
so that $\eta_v(h)$ is at most the rejection probability.

\begin{lemma}\label{lem:vertex-test}
For every $v\in X_m(0)$ and $h\in\F_s^{T(v)}$,
\[
 \dist(h,C_v)\le O(s^{12})\cdot\eta_v(h).
\]
\end{lemma}
\begin{proof}
Let $v$ be of type $k$ and write $\eta=\eta_v(h)$. We use the
parametrization $\psi_v(t)=(\mathbf q(t);a,b)$ of \cref{thm:star},
where $\mathbf q=(q_1,q_2,q_3,q_4)$. In these coordinates we write
$h(t)=h(\mathbf q;a,b)$.

We first show that $h$ is close to a function of $\mathbf q$ alone.
Recall that $d_\gamma=0$. By \eqref{eq:chart-moves}, on an edge of
type $k+1$, fixing $\alpha,\beta$ and varying $\gamma$ amounts to
fixing $\mathbf q,b$ and varying $a$. By \cref{prop:structure}(1),
the six possible choices of edge type and direction are equally likely.
Thus, conditioned on choosing an edge of type $k+1$ and direction
$\gamma$, the expected distance of $h|_L$ from a constant is at most
$6\eta$. Applying
\cref{lem:admissible} in each such edge and averaging, we get
\[
 \Pr_{\mathbf q,a,a',b}\bigl[h(\mathbf q;a,b)\ne h(\mathbf q;a',b)\bigr]\le 12\eta .
\]
Similarly, using the edges of type $k+2$, we get the same bound when
we replace $b$ by $b'$. By a union bound, for independent uniformly random $\mathbf q,a,b,a',b'$,
\[
 \Pr\bigl[h(\mathbf q;a,b)\ne h(\mathbf q;a',b')\bigr]=O(\eta).
\]
By averaging, we can fix $a',b'$ so that $g(\mathbf q)=h(\mathbf q;a',b')$
satisfies $\dist(h,\tilde g)=O(\eta)$, where
$\tilde g(\mathbf q;a,b)=g(\mathbf q)$.

We next show that $g$ is close to a codeword of $\cS_j$.
Since a random point on the line chosen by the tester is uniform in
$T(v)$, we have by the triangle inequality that $\eta_v(\tilde g)\le\eta_v(h)+\dist(h,\tilde g)=O(\eta)$.

To apply \cref{cor:line-robust}, we first bound the four rejection
probabilities $\vartheta_1,\ldots,\vartheta_4$ in terms of $\eta_v(\tilde g)$.
Suppose first that the tester chooses an edge of type $k+1$ and
direction $\alpha$. By \eqref{eq:chart-moves}, it checks whether $\tau\mapsto g\bigl(q_1+\tau\xi(1,-b),q_2,q_3,q_4\bigr)$ has degree at most $d_\alpha$ on $\F_s$. Here $q_2,q_3,q_4$ corresponds to a uniform row of $g$ in the first
coordinate. Even after fixing $q_2,q_3,q_4$, the variables
$q_1$, $\xi$, and $b$ are independent and uniform in $\F_q^2$,
$\F_q^\times$, and $\F_q$, respectively. In particular, $(\xi,-b\xi)$
is uniform in $\F_q^\times\times\F_q$, so the line is a uniform
non-vertical $\F_s$-line in the row and so the rejection probability
is $\vartheta_1$.

Similarly, on edges of type $k+1$, testing in direction $\beta$ gives
rejection probability $\vartheta_2$, and on edges of type $k+2$,
testing in directions $\alpha$ and $\beta$ gives rejection probabilities
$\vartheta_3$ and $\vartheta_4$ respectively, which gives $\eta_v(\tilde g)\ge\frac{1}{6s}\sum_{i=1}^4\vartheta_i$. By \cref{cor:line-robust}, there is therefore an $F\in\cS_j$ with
\[
 \dist(g,F)\lesssim s^{11}\sum_{i=1}^4\vartheta_i
 \lesssim s^{12}\eta_v(\tilde g)=O(s^{12})\cdot\eta.
\]

Finally, by \cref{thm:star}, the function $S(t)=F(\mathbf q(t)) \in C_v$. Since $\mathbf q(t)$ is uniform for uniform $t\in T(v)$, we have
$\dist(\tilde g,S)=\dist(g,F)$ and so by the triangle inequality we get the desired
\[
 \dist(h,C_v)\le\dist(h,S)
 \le\dist(h,\tilde g)+\dist(g,F)
 \le O(s^{12})\cdot\eta. \qedhere
\]
\end{proof}

\begin{proof}[Proof of \cref{thm:local-agreement}]
By \cref{lem:vertex-test}, we may choose $\mu\ge1$ with $\mu=O(s^{12})$
such that $\dist(h,C_v)\le \mu\eta_v(h)$ for every $v$ and $h$.
Take $\kappa=\mu/\delta=O(s^{14})$. Part~(1) follows immediately since
$\eta_v(h)\le\varepsilon_v$. To deduce part~(2), we follow
\cite[Lemma~2.9]{DinurELLM22}.

Fix a vertex $v$ of type $k$. Let $\{z_e\in C_e\}_{e\ni v}$ have disagreement $\eta$. Each triangle $t\in T(v)$ contains exactly one edge $e$ of type $k+1$ through $v$, and we let $h\in\F_s^{T(v)}$ be given by $h(t)=z_e(t)$ for this edge $e$. On the lines in edges $e$ of type $k+1$, $h$
agrees with $z_e\in C_e$. On the lines in edges $e$ of type $k+2$, the distance of $h$ from
the code is at most its distance from $z_e$, which averages to $\eta$. Hence $\eta_v(h)\le\eta/2$,
and \cref{lem:vertex-test} gives $S\in C_v$ with $\dist(h,S)\le \mu\eta/2$. The views on the
edges of type $k+2$ differ from $h$ on only an $\eta$ fraction of $T(v)$, so by the triangle
inequality and \eqref{eq:star-average},
\[
 \E_{e\ni v}\dist\bigl(z_e,S|_{T(e)}\bigr)\le(\mu+1)\eta/2\le \mu\eta .
\]
Whenever $z_e\ne S|_{T(e)}$, the two are distinct codewords of $C_e$, so their relative
distance is at least $\delta$ by \eqref{eq:edge-distance}. Hence
$\Pr_{e\ni v}[z_e\ne S|_{T(e)}]\le \mu\eta/\delta=\kappa\eta$, as desired.
\end{proof}

\subsubsection{Local-to-global}\label{sec:local-to-global}

\begin{figure}[!htp]
\centering
\begin{tikzpicture}[font=\small,line cap=round,>=Stealth,
  bad/.style={line width=1.5pt,red!75!black},
  dot/.style={circle,fill=black,inner sep=1.5pt}]
  \foreach \a/\b in {0/0,3.0/1}{
    \begin{scope}[xshift=\a cm]
      \coordinate (v) at (-.88,0);
      \coordinate (x) at (.88,0);
      \coordinate (y) at (0,1.34);
      \draw[black!45] (v)--(y)--(x);
      \draw[bad] (v)--(x);
      \ifnum\b=0 \draw[bad] (v)--(y);
      \else       \draw[bad] (x)--(y); \fi
      \node[dot,label=below:{$v$}] at (v) {};
      \node[dot,label=below:{$x$}] at (x) {};
      \node[dot,label=above:{$y$}] at (y) {};
    \end{scope}
  }
  \node at (1.5,.55) {or};
  \node at (1.5,-.98) {$\delta\nu\le\E[B_{vx}B_{vy}+B_{vx}B_{xy}]$};
  \draw[->] (4.12,.67)--node[above] {symmetry} (6.08,.67);
  \foreach \a in {7.3,12.25}{
    \begin{scope}[xshift=\a cm]
      \draw[bad] (-.88,1.34)--(0,0)--(.88,1.34);
      \node[dot,label=below:{$v$}] at (0,0) {};
      \node[dot,label=above:{$x$}] at (-.88,1.34) {};
      \node[dot,label=above:{$y$}] at (.88,1.34) {};
    \end{scope}
  }
  \draw[blue!70!black,thick,dashed] (6.42,1.34)--(8.18,1.34);
  \node at (7.3,-.98) {$\E[B_{vx}B_{vy}]$};
  \draw[->] (8.55,.67)--node[above] {expansion in $X_v$} (11,.67);
  \node at (12.25,-.98) {$\E\nu_v^2$};
\end{tikzpicture}
\caption{Here red edges are \emph{bad}. If $vx$ is bad and $w_v,w_x$ differ at
$vxy$, then one of the two pairs of red edges is bad. By symmetry it suffices to
count the first pair.}
\label{fig:moment-lower}
\end{figure}
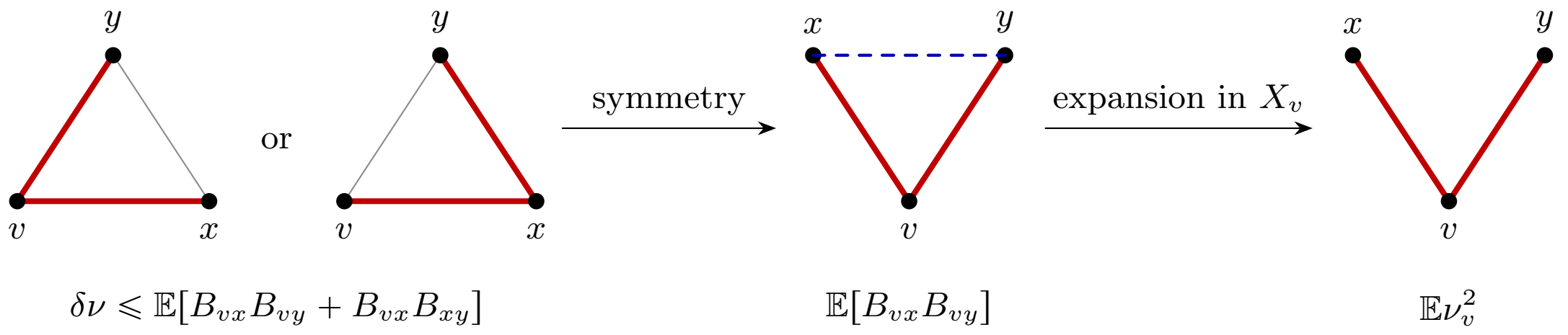

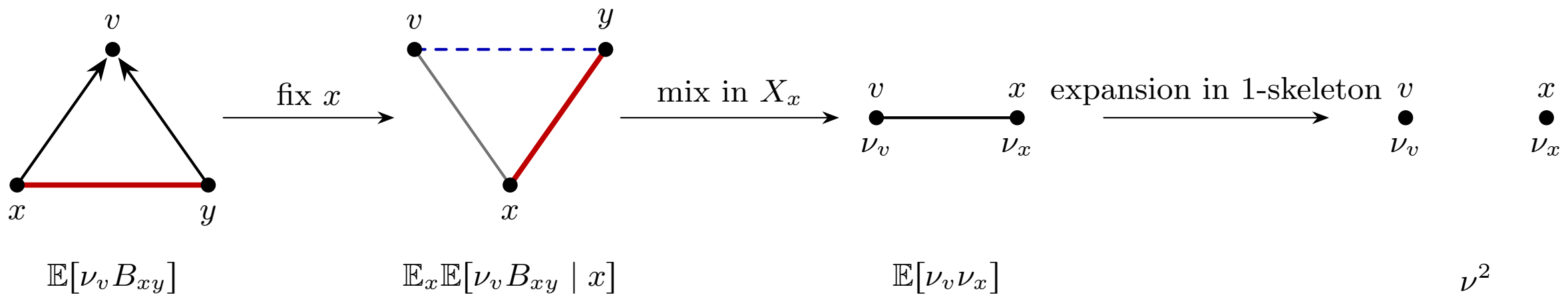
\begin{figure}[!htp]
\centering
\begin{tikzpicture}[font=\small,line cap=round,>=Stealth,
  bad/.style={line width=1.5pt,red!75!black},
  dot/.style={circle,fill=black,inner sep=1.5pt}]
  \draw[->,thick] (-.95,0)--(-.055,1.27);
  \draw[->,thick] (.95,0)--(.055,1.27);
  \draw[bad] (-.95,0)--(.95,0);
  \node[dot,label=above:{$v$}] at (0,1.35) {};
  \node[dot,label=below:{$x$}] at (-.95,0) {};
  \node[dot,label=below:{$y$}] at (.95,0) {};
  \node at (0,-.92) {$\E[\nu_vB_{xy}]$};
  \draw[->] (1.1,.67)--node[above] {fix $x$} (2.8,.67);
  \begin{scope}[xshift=3.95cm]
    \draw[black!55,thick] (0,0)--(-.95,1.35);
    \draw[bad] (0,0)--(.95,1.35);
    \draw[dashed,thick,blue!70!black] (-.95,1.35)--(.95,1.35);
    \node[dot,label=above:{$v$}] at (-.95,1.35) {};
    \node[dot,label=above:{$y$}] at (.95,1.35) {};
    \node[dot,label=below:{$x$}] at (0,0) {};
    \node at (0,-.92) {$\E_x\E[\nu_vB_{xy}\mid x]$};
  \end{scope}
  \draw[->] (5.05,.67)--node[above] {mix in $X_x$} (7.22,.67);
  \draw[thick] (7.59,.67)--(8.99,.67);
  \foreach \a/\b in {7.59/v,8.99/x,12.85/v,14.25/x}{
    \node[dot,label=above:{$\b$},label=below:{$\nu_{\b}$}] at (\a,.67) {};
  }
  \node at (8.29,-.92) {$\E[\nu_v\nu_x]$};
  \draw[->] (9.85,.67)--node[above] {expansion in 1-skeleton} (12.09,.67);
  \node at (13.55,-.92) {$\nu^2$};
\end{tikzpicture}
\caption{The local views proposed to $v$ by
its neighbors $x$ and $y$ can disagree at $vxy$ only if the opposite edge $xy$ is
bad. To bound the probability that the opposite edge is bad, we first average over
$y$ in the link of $x$, and then over $v,x$ in the 1-skeleton
(see \cref{lem:edge-moments}(2)).}
\label{fig:moment-upper}
\end{figure}

To prove \cref{lem:gap}, we pick a random endpoint $v$ of a random bad edge and compare
the fraction of bad edges at $v$ before and after the best change of $w_v$.
\begin{itemize}
\item \emph{Before correcting $v$.} The expected fraction of bad edges containing $v$ is at least $\delta/2-\lambda$. Indeed, if
      $vx$ is bad, then $w_v|_{T(vx)}$ and $w_x|_{T(vx)}$ are distinct codewords of $C_{vx}$, so they disagree on at least a $\delta$ fraction of the triangles $vxy$.
      At each of these triangles $w_y$ disagrees with $w_v$ or with $w_x$, so $vy$ or $xy$ is bad as well (see \cref{fig:moment-lower}).
\item \emph{After correcting $v$.} After the best change of $w_v$, the expected fraction of bad edges containing $v$ is $O(\kappa(\nu+\lambda))$. Indeed, let each
      neighbor $x$ of $v$ propose its local view $w_x|_{T(vx)}$. This gives us a
      collection of local views, one for each edge containing $v$. Two such
      views can disagree on $vxy$ only if $xy\in R$. Since the links of $X$ and its $1$-skeleton are spectral expanders, the
      fraction of edges of the link $X_v$ that belong to $R$ is
      $O(\nu+\lambda)$ on average over $v$ (see \cref{fig:moment-upper}) and then
      by the agreement testability at each $v$ we get the desired bound.
\end{itemize}

\begin{remark}
While our local-to-global argument follows the local correction algorithm
of \cite{DinurELLM22,DLZ25}, we have a slight simplification of its analysis.
In \cite{DLZ25}, one runs the algorithm until no single correction
decreases the number of bad edges, and then shows that the set of
remaining bad edges is either empty or large. Here, a second
moment argument on a random endpoint of a random bad edge shows directly that, as long as the fraction
of bad edges is small and nonzero, there is a local correction that
decreases the fraction of bad edges at some vertex by $\Omega(\delta)$.
As a minor side benefit, we also avoid losing a factor of the degree
of the complex in the soundness bound.
\end{remark}

\begin{proof}[Proof of \cref{lem:gap}]
For each vertex $v$, let $\nu_v$ be the fraction of edges containing $v$
that belong to $R$. Choose $w_v'\in C_v$ so as to minimize this fraction
when we replace $w_v$ by $w_v'$ and leave all other local views unchanged.
Denote the resulting fraction by $\nu_v'$.

Let $(v,x,y)$ be a random triangle with its vertices in random order,
and write $B_{vx}=\one[vx\in R]$ as in \cref{lem:edge-moments}.
To show that $\nu_v-\nu_v'\ge\delta/4$ for some $v$, it suffices
to show this in expectation conditioned on $vx\in R$. Since
$\Pr[vx\in R\mid v]=\nu_v$ and $\Pr[vx\in R]=\nu$, this amounts to showing
\begin{equation}\label{eq:weighted-decrease}
 \E\bigl[\nu_v(\nu_v-\nu_v')\bigr]
 =\nu\,\E\bigl[\nu_v-\nu_v'\mid vx\in R\bigr]
 \ge\frac\delta4\,\nu .
\end{equation}

\emph{Before correcting $v$: many bad edges at $v$.} Fix an edge $vx\in R$. By definition,
$w_v|_{T(vx)}$ and $w_x|_{T(vx)}$ are distinct codewords of $C_{vx}$.
Thus, for at least a $\delta$ fraction of the triangles $vxy\in T(vx)$, we have
$w_v(vxy)\ne w_x(vxy)$. On each such triangle $w_y$ must disagree
with at least one of $w_v,w_x$, and so either $vy\in R$ or $xy\in R$.
Averaging over $vx$, we get
\[
 \delta\nu\le\E\bigl[B_{vx}(B_{vy}+B_{xy})\bigr]
 =2\,\E[B_{vx}B_{vy}]\le2\,\E[\nu_v^2]+2\lambda\nu ,
\]
where the equality is by symmetry between $v$ and $x$
(see \cref{fact:sampling}) and the last inequality is by
\cref{lem:edge-moments}(1).

\emph{After correcting $v$: few bad edges at $v$.} Fix a vertex $v$. For every neighbor $x'$
of $v$, let $z_{vx'}=w_{x'}|_{T(vx')}\in C_{vx'}$. Consider the
agreement test for this collection of local views. If
$z_{vx}(vxy)\ne z_{vy}(vxy)$ then $w_x(vxy)\ne w_y(vxy)$, and in
particular $xy\in R$. Thus the rejection probability is
\[
 \eta_v:=\Pr_{xy\in X_v(1)}[z_{vx}(vxy)\ne z_{vy}(vxy)]
 \le\Pr_{xy\in X_v(1)}[xy\in R]=\E[B_{xy}\mid v].
\]
By agreement testability, there is a codeword in $C_v$ that agrees
with $z_e$ on all but a $\kappa\eta_v$ fraction of the edges $e$ containing
$v$. This holds also for $\eta_v=1$ since $\kappa\ge1$. Our choice of
$w_v'$ maximizes this agreement. After the replacement, the edge $vx'$ is bad exactly when $w_v'|_{T(vx')}\ne z_{vx'}$, so
$\nu_v'\le \kappa\eta_v\le \kappa\,\E[B_{xy}\mid v]$. Multiplying by $\nu_v$ and averaging over $v$,
\cref{lem:edge-moments}(2) gives
\[
 \E[\nu_v\nu_v']\le \kappa\,\E[\nu_vB_{xy}]\le \kappa(2\nu+4\lambda)\,\nu .
\]

\emph{Conclusion.} Since $\lambda\le \kappa\lambda$ and $\kappa(\nu+\lambda)\le\delta/32$, it follows that
\[
 \E\bigl[\nu_v(\nu_v-\nu_v')\bigr]\ge\Bigl(\frac\delta2-\lambda-2\kappa\nu-4\kappa\lambda\Bigr)\nu
 \ge\Bigl(\frac\delta2-5\kappa(\nu+\lambda)\Bigr)\nu\ge\frac\delta4\,\nu ,
\]
which proves \eqref{eq:weighted-decrease}.
\end{proof}

\section{Statement of AI use}

Our starting point was the question of whether the planting method of
\cite{DLZ25} could give constant rate if one plants lifted Reed-Solomon
codes instead. Since achieving high rate in this way requires allowing high degrees, this led us to look for variants of the Kaufman-Oppenheim coset
complex with enough affine structure to support lifted codes of high degree in
different coordinates and also ideally such that the local code at each vertex is a
tensor code (motivated by the author's recent work on quantum LTCs). We tried replacing $\F_q[t]$ by multivariate polynomial rings, without success. In extended interactions with
ChatGPT Astra~6.0 and~6.2 in which we described this approach and incrementally worked through the obstacles we faced, it was ultimately suggested to consider the non-commutative matrix coset complex used here, which supports exactly the lifted Reed-Solomon codes. Claude Opus 5.5 was also used for polishing and copyediting the manuscript as well as making the TikZ figures. 

\bibliographystyle{alpha}
\bibliography{ref.bib}

\end{document}